\documentclass[aps,prx,reprint,letterpaper,superscriptaddress,amsmath,amssymb,floatfix]{revtex4-2}
\usepackage{amsthm}
\ifdefined\pdfminorversion\pdfminorversion=7\relax\fi
\usepackage{graphicx}
\usepackage{microtype}
\usepackage{xcolor}
\definecolor{refBlue}{HTML}{305F8D}
\usepackage[colorlinks=true,allcolors=black,linkcolor=refBlue,citecolor=teal,urlcolor=teal]{hyperref}
\hypersetup{pdftitle={An Exponential Memory Hierarchy in Quantum Learning: Causal Limits on Qubit Reuse}}
\graphicspath{{figures/}}

\newcommand{\ket}[1]{\lvert #1\rangle}
\newcommand{\bra}[1]{\langle #1\rvert}
\newcommand{\tr}{\operatorname{Tr}}
\newcommand{\sym}{\mathrm{sym}}
\newcommand{\E}{\mathbb{E}}
\newcommand{\Rdev}{\mathcal{R}}
\newcommand{\Sdev}{\mathcal{S}}
\newcommand{\coloneqq}{\mathrel{\mathord{\mathop{:}}\mathord{=}}}

\theoremstyle{plain}
\newtheorem{observation}{Observation}
\newtheorem{theorem}{Theorem}

\newtheorem{appendixtheorem}{Theorem}[section]

\newtheorem{memorylemma}{Lemma}[section]

\newtheorem{orderlemma}{Lemma}[section]

\newtheorem{orbitlemma}{Lemma}[section]

\newtheorem{orbitprop}{Proposition}[section]

\AddToHook{cmd/appendix/after}{%
  \setcounter{secnumdepth}{2}%
  }

\begin{document}

\title{An Exponential Memory Hierarchy in Quantum Learning:\texorpdfstring{\\}{ }Causal Limits on Qubit Reuse}
\author{Zhenhuan Liu}
\email{qubithuan@gmail.com}
\affiliation{Quantum Research Center, Technology Innovation Institute (TII), Abu Dhabi, United Arab Emirates}
\author{Chang Liu}
\affiliation{Yau Mathematical Sciences Center, Tsinghua University, Beijing 100084, China}
\author{Yifan Tang}
\affiliation{\mbox{Dahlem Center for Complex Quantum Systems, Freie Universit\"at Berlin, 14195 Berlin, Germany}}

\begin{abstract}
Quantum learning can benefit exponentially from quantum memory, measured by the total number of working qubits in the processor. Yet many analyses of this advantage limit the number of copies per joint measurement, leaving the processor size implicit. By resetting some registers while preserving others, a processor of fixed width can coherently process arbitrarily many copies. We show that an exponential hierarchy in quantum memory persists even with unlimited state resets. For every fixed integer $k\geq3$, we construct a multipartite entanglement monotone of $n$-qubit pure states whose estimation at fixed accuracy and confidence requires only a constant number of copies with $kn$ working qubits, but $2^{\Theta_k(\eta n)}$ copies with $\lfloor(k-\eta)n\rfloor$ qubits for any fixed $0<\eta\leq1$. We trace this hierarchy to causality, which requires all quantum information needed to compare earlier and later copies to pass through the limited memory retained between arrivals. To isolate the role of causality, we keep the input sequence fixed and show that coherent control of the reset order alone reduces the sample complexity from exponential to constant with just $n+1$ working qubits accessible to the learner. With causality restrictions, the exponential memory hierarchy extends beyond estimating a single monotone to recognizing multipartite entanglement structure. Quantum memory thus provides a quantitative link among multipartite entanglement, quantum learning, and causality.
\end{abstract}
\maketitle

\section{Introduction}
Quantum learning seeks to infer properties of quantum states and processes from experiments~\cite{aaronson2007learnability,aharonov2022measurement,huang2022experiments}. The intrinsic fragility of quantum information, reflected in the no-cloning principle and measurement-induced disturbance, can make quantum learning more demanding than classical learning. A key figure of merit is the \emph{sample complexity}, the minimum number of state copies or channel uses required at a given accuracy and confidence. For some tasks, this cost grows exponentially with system size~\cite{huang2021bounds,chen2021memory}. A central goal of quantum learning theory is therefore to understand the physical origins of such costs and identify quantum resources that can reduce them.

Quantum memory, measured by processor width in qubits, can yield exponential savings in two broad classes of tasks. The first concerns nonlinear properties, from state overlaps~\cite{anshu2022distributed,gong2026purity} to higher moments~\cite{peng2025experimental,li2026nonlinear}, with applications spanning virtual cooling~\cite{cotler2019cooling}, quantum error mitigation~\cite{huggins2021distillation,koczor2021suppression,liu2025virtualchannel}, quantum benchmarking~\cite{wallman2015coherence,elben2020crossplatform}, and entanglement detection~\cite{elben2020mixed,yu2021optimalpt}. By the linearity of quantum mechanics, the purity $\operatorname{Tr}(\rho^2)$ of an $n$-qubit state cannot be the expectation value of any single-copy observable. Yet it is simply the expectation of the two-copy SWAP operator~\cite{ekert2002direct}. At fixed accuracy, doubling the memory from $n$ to $2n$ qubits thus reduces the sample cost from exponential in $n$ to $O(1)$~\cite{chen2021memory,gong2026purity,li2026limitedpurity}. The second concerns simultaneously learning many linear observables~\cite{aaronson2020shadow,huang2020shadows,badescu2024analysis,king2025triply,li2026one}, where the uncertainty principle limits joint measurements of incompatible observables~\cite{wehner2008uncertainty,chengongye2024,xu2026limited}. For example, the Pauli strings $P$ do not all commute, but the observables $P\otimes P$ commute and have means $\langle P\rangle^2$. The same increase in memory thus reduces the cost of estimating all $|\langle P\rangle|$ from exponential in $n$ to $O(n)$~\cite{chen2021memory,huang2022experiments,chengongye2024}. Both kinds of advantage extend to channels, through unitarity estimation~\cite{girling2022unitarity,chen2023unitarity} and the simultaneous estimation of Pauli channel eigenvalues~\cite{chen2022pauli,chen2024tight,chen2025logmemory,kim2026ancilla}.

\begin{figure}[!t]
\centering
\includegraphics[width=\columnwidth]{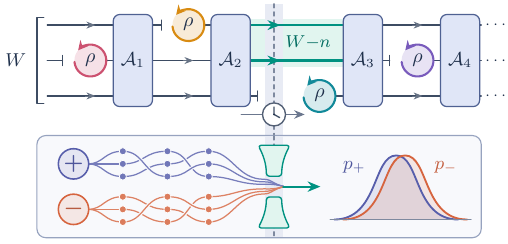}
\caption{\textbf{Causal limits on quantum learning.} Reserving $n$ of the processor's $W$ qubits for the next copy leaves at most $W-n$ qubits to carry quantum information across the shaded cut. Different patterns of multipartite entanglement can then yield nearly identical measurement statistics.}
\label{fig:reset}
\end{figure}

These advantages obtained by using two copies of a state at once led to the study of a finer hierarchy in the number of copies measured jointly. In the batch model, the learner groups the input copies into batches and performs a joint measurement on each batch, retaining only classical information between batches. It is known that for any $t\in\mathbb{N}_+$, some learning tasks are exponentially hard with $t$ copies per batch but easy with $\operatorname{poly}(t,n)$ copies per batch~\cite{chen2021replicahierarchy}. Recent work showed that increasing the batch size by just one copy can exponentially reduce the sample complexity in both classes mentioned above. For nonlinear properties, increasing the batch size from $t-1$ to $t$ reduces the sample complexity of estimating $\tr(O\rho^t)$ from exponential to constant, for fixed $t>2$ and a broad class of observables $O$~\cite{ye2025replica}. For simultaneous estimation of multiple observables, the sample complexity reduces from exponential to $O(n)$ for learning the magnitudes of all Weyl--Heisenberg expectation values on $n$ qudits of fixed dimension $t\geq2$ not divisible by four~\cite{noller2026hierarchy}.

\begin{table}[!t]
\caption{\textbf{Memory hierarchy with unlimited resets.} Copies needed to estimate a multipartite entanglement monotone at fixed accuracy and confidence for any fixed integer $k\geq3$. The subscript $k$ indicates that the implicit constants may depend on $k$. The external width excludes the internal environments of the reset devices.}
\label{tab:hierarchy}
\begin{ruledtabular}
\begin{tabular}{lcc}
Causal order of resets & Width $W$ & Copies \\
\hline
Definite & $W\geq kn$ & $\Theta_k(1)$ \\
Definite & $n\leq W<kn$ & $2^{\Theta_k(kn-W)}$ \\
Coherently controlled & $n+1$ external & $O_k(1)$
\end{tabular}
\end{ruledtabular}
\end{table}

The $t$ copies involved in a joint measurement, however, need not all be present at once. By resetting the input register while preserving the others, a learner can coherently process arbitrarily many copies with a fixed number of working qubits~\cite{yirka2021resets,czarnik2021request,ye2025replica}. This number, the processor width $W$, is often the limiting factor in practice~\cite{chen2021memory,chengongye2024,gong2026purity,arunachalam2026stabilizer}. An exponential separation between batch sizes therefore need not imply one between processor widths. A natural question is \emph{whether an exponential memory hierarchy persists even with unlimited state resets}~\cite{chen2021replicahierarchy,ye2025replica}.

In this work, we answer this question in the affirmative and our main results are summarized in Table~\ref{tab:hierarchy}. 
For every fixed integer $k\geq3$, we construct a multipartite entanglement monotone on $n$-qubit pure states. At a fixed accuracy depending only on $k$, a constant number of copies suffices to estimate it at width $kn$. When the processor width $W$ falls below $kn$, the sample complexity grows exponentially in the gap $kn-W$.
Beyond linearity and the uncertainty principle, this memory hierarchy highlights how \emph{causality} limits quantum learning. Under a definite causal order of resets, all quantum information carried from earlier copies to later ones must pass through the limited memory retained between arrivals, as illustrated in Fig.~\ref{fig:reset}. To isolate the role of causal order, we retain the same sequential access to state copies and coherently control only the order in which the reset devices are used. As shown in the last row of Table~\ref{tab:hierarchy}, this reduces the sample cost from exponential to constant with just $n+1$ external working qubits. Under a definite causal order, we also establish a memory hierarchy for testing local unitary equivalence, revealing a connection to the quantum marginal problem. In particular, even a slight increase in the required precision can cause a sharp jump in the quantum memory needed for constant-copy testing.

\section{Quantum memory and state resets}
The batch hierarchies for nonlinear property estimation and simultaneous estimation of multiple observables both assume that the learner retains only a classical record between batches. We now examine the quantum memory requirements of the corresponding $t$-copy protocols when registers can be reset and reused.

In our model, the processor width $W$ counts all working qubits, including input registers and ancillas. Independent copies of an unknown $n$-qubit state $\rho$ arrive one at a time, each counting as one sample. Each copy must be loaded in full before any operation on it can be performed. Consequently, at most $W-n$ qubits can retain quantum information from earlier copies at each arrival~\cite{chiribella2009networks,bisio2012memory}. We allow arbitrary quantum operations conditioned on an unrestricted classical record and permit unlimited state resets in a definite causal order. For $W>n$, the learner can retain quantum information across arbitrarily many inputs.

\begin{figure}[!t]
\centering
\includegraphics[width=\columnwidth]{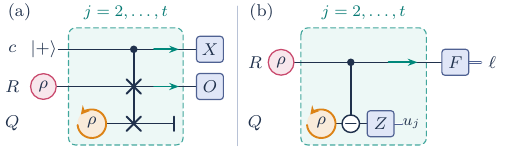}
\caption{\textbf{Reusing quantum memory across copies.}
Each iteration of the dashed box resets $Q$ and loads a fresh copy. Blue boxes denote measurements.
(a) The vertical bar denotes discarding the state of $Q$ after the controlled swap.
(b) The circled minus denotes sitewise subtraction of $R$ from $Q$ modulo $t$. Measurements in the computational ($Z$) and Fourier ($F$) bases yield $u_j$ and $\ell$, respectively.}
\label{fig:sequential}
\end{figure}

Both circuits in Fig.~\ref{fig:sequential} load the first copy into $R$ and reuse $Q$ for successive inputs. In Fig.~\ref{fig:sequential}(a), a qubit $c$ initialized in $\ket{+}$ controls a swap between $R$ and each fresh copy in $Q$. The product of the final Pauli $X$ and observable $O$ outcomes has mean $\tr(O\rho^t)$~\cite{ye2025replica}. Figure \ref{fig:sequential}(b) implements the generalized Bell measurement one copy at a time, as noted in Ref.~\cite{noller2026hierarchy}. For every Weyl--Heisenberg string $P$ on $n$ qudits of dimension $t$, the measurement outcomes $(u_2,\ldots,u_t,\ell)$ determine an eigenvalue of $P^{\otimes t}$ with mean $[\tr(P\rho)]^t$. Taking the $t$th root of the modulus of each sample mean yields estimates of $|\tr(P\rho)|$.

Observation~\ref{obs:sequential} shows that the sample complexity bounds of the $t$-copy protocols in Refs.~\cite{ye2025replica,noller2026hierarchy} can be achieved using only two copy-sized registers and at most one control qubit. The proof is given in Appendix~\ref{app:prelim}.

\begin{observation}\label{obs:sequential}
Fix an integer $t\geq2$, additive error $0<\varepsilon<1/2$, and success probability at least $2/3$. With state resets, $2n+1$ qubits and $O(1)$ copies suffice to estimate $\tr(O\rho^t)$ for an unknown $n$-qubit state $\rho$ and any given observable $O$ with $\|O\|_\infty\leq1$. For an unknown state on $n$ qudits of dimension $t$, $2n$ such qudits and $O(n)$ copies suffice to estimate all Weyl--Heisenberg magnitudes simultaneously.
\end{observation}

These examples show that, with unlimited state resets, an exponential separation between batch sizes need not imply an exponential hierarchy in processor width.

\section{An exponential memory hierarchy}\label{sec:hierarchy}
We establish an exponential hierarchy in processor width for estimating a family of multipartite entanglement monotones, even with unlimited state resets. Consider an $n$-qubit pure state $\ket{\psi}$ partitioned into $p\geq2$ nonempty subsystems. For an integer $t\geq2$, let $\Pi_{\mathrm{sym}}^{(t)}(a)$ denote the projector onto the symmetric subspace of $t$ copies of subsystem $a$~\cite{harrow2013product,bao2026tolerant}. We define
\begin{equation}
 E_t(\psi)=1-\bra{\psi}^{\otimes t}\bigotimes_{a=1}^{p}\Pi_{\sym}^{(t)}(a)\ket{\psi}^{\otimes t}.
 \label{eq:test}
\end{equation}
As shown in Appendix~\ref{app:mono}, $E_t$ is a multipartite entanglement monotone on pure states. It vanishes exactly on product states across the subsystems and cannot increase on average under local operations and classical communication. For $t=2$ and $p=2$, $E_2=[1-\tr(\rho_A^2)]/2$ measures bipartite entanglement. For $p>2$, $E_2=1-2^{-p}\sum_S\tr(\rho_S^2)$, where $S$ runs over all subsets of $\{1,\ldots,p\}$~\cite{beckey2021computable,foulds2024qudit}. This quantity is closely related to multipartite concurrence~\cite{carvalho2004decoherence}. For balanced partitions with $p=t\geq3$, we characterize the trade-off between processor width and the sample complexity of estimating $E_t$.
\begin{theorem}\label{thm:hierarchy}
Fix an integer $t\geq3$ and let $\gamma_t=\lfloor t^2/4\rfloor/t$. Consider a known partition of the $n$ qubits into $p=t$ subsystems whose sizes differ by at most one qubit. For all sufficiently large $n$, the worst-case sample complexity of estimating $E_t$ on $n$-qubit pure states with $W\geq n$ working qubits and unlimited state resets in a definite causal order is
\begin{equation}
 2^{\Theta_t(1+((1+\gamma_t)n-W)_+)}.
 \label{eq:hierarchy}
\end{equation}
Here $(x)_+=\max\{x,0\}$. We fix a sufficiently small additive error depending only on $t$ and require success probability at least $2/3$.
\end{theorem}
With unlimited state resets, a constant number of copies suffices for $W\geq(1+\gamma_t)n$. Below this threshold, the cost grows exponentially in the memory shortfall $(1+\gamma_t)n-W$. For $t=4(k-1)$, we have $\gamma_t=k-1$, so Theorem~\ref{thm:hierarchy} gives the first two rows of Table~\ref{tab:hierarchy}. Appendix~\ref{app:hierarchy} gives the full proof.

\begin{figure}
\centering
\includegraphics[trim=1pt 1pt 1pt 1pt]{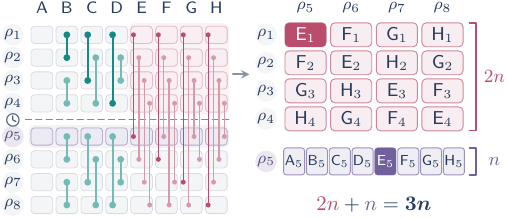}
\caption{\textbf{The memory cost of pending swaps.} On the left, rows label copies and columns label subsystems of $n/8$ qubits each. Green lines connect pairs of subsystems on the same side of the dashed cut, while red lines connect pairs on opposite sides. Darker lines highlight copy~1. The right grid groups the 16 retained subsystems by the copy they await. The highlighted pair $\mathsf{E}_1,\mathsf{E}_5$ can be compared only once the full fifth copy arrives.}
\label{fig:eight}
\end{figure}

To understand the origin of the memory threshold, we expand the projectors in Eq.~\eqref{eq:test} to obtain $E_t=1-(t!)^{-p}\sum_\pi z_\pi$, where $z_\pi=\bra{\psi}^{\otimes t}V_\pi\ket{\psi}^{\otimes t}$~\cite{brun2004polynomial,leifer2004invariants}. For $\pi=(\pi_1,\ldots,\pi_p)$, $V_\pi$ sends subsystem $a$ of copy $i$ to copy $\pi_a(i)$. Figure~\ref{fig:eight} shows one such term for $p=t=8$ with equal-sized subsystems. Each pair of copies is linked by a single swap. Suppose we measure each swap as soon as both subsystems are available. After processing $j$ copies, this protocol retains one subsystem of $n/8$ qubits for each of the $j(8-j)$ swaps crossing the cut. The number of pending swaps peaks at the dashed cut after copy~4, where 16 retained subsystems occupy $2n$ qubits. Loading copy~5 in full brings the peak width to $3n$ qubits. More generally, the largest cut of the complete graph on $t$ vertices has $\max_{j=0,\ldots,t}j(t-j)=\lfloor t^2/4\rfloor$ edges. For $t$ equal-sized subsystems, each retained subsystem occupies $1/t$ of a copy, giving the factor $\gamma_t=\lfloor t^2/4\rfloor/t$ in Theorem~\ref{thm:hierarchy}.

To go beyond the specific protocol in Fig.~\ref{fig:eight}, we turn any sufficiently accurate estimator of $E_t$ into a binary hypothesis test~\cite{chen2021memory}. We construct two ensembles of pure states $\rho_{\pm,\phi}$ differing by a relative sign, with the same random local phases $\phi$ shared across all copies. Despite having identical Schmidt spectra across every bipartition of the prescribed subsystems, the two ensembles exhibit distinct multipartite entanglement structures, as witnessed by a constant gap in their $E_t$ values depending only on $t$. Writing $\Delta_N=\E_\phi\left[\rho_{+,\phi}^{\otimes N}-\rho_{-,\phi}^{\otimes N}\right]$, we show that $\Delta_N=0$ for $N<t$, whereas $\Delta_t\neq0$. At the accuracy of Theorem~\ref{thm:hierarchy}, comparing the estimate with the midpoint of the two values identifies the sign with probability at least $2/3$. Thus the effect $F$ for reporting $+$ satisfies $|\tr(F\Delta_N)|\geq1/3$.

Across any time cut, the learner can transmit an unrestricted classical record and at most $W-n$ qubits, as illustrated in Fig.~\ref{fig:reset}. Since the sign information may be concentrated in different parts of the input sequence, we allow each term in a decomposition $\Delta_N=\sum_\alpha Z_\alpha$ to have its own cut. We obtain (see Lemma~\ref{lem:memory-cut} in Appendix~\ref{app:lower})
\begin{equation}
 |\tr(F\Delta_N)|\leq 2^{W-n}\sum_\alpha
 \min_{1\leq s<N}\|Z_\alpha^{\Gamma_s}\|_1,
 \label{eq:causal-cuts}
\end{equation}
where $\Gamma_s$ denotes partial transposition on the first $s$ copies and $\|\cdot\|_1$ is the trace norm. The minimization is possible because the same effect $F$ obeys the causal bound at every cut.
For our ensembles, there exists a decomposition in which partial transposition at suitable cuts forces repeated basis coordinates (Lemma~\ref{lem:memory-decomp} in Appendix~\ref{app:lower}). This bounds the sum in Eq.~\eqref{eq:causal-cuts} by $N^{O_t(1)}2^{-\gamma_t n}$. Since $|\tr(F\Delta_N)|\geq1/3$, the sample complexity must grow exponentially in the memory shortfall $g=((1+\gamma_t)n-W)_+$.

For the upper bound, each trial samples $\pi$ uniformly and uses $t$ copies to estimate $\operatorname{Re}z_\pi$. By independently ordering the ket and bra indices, we can process all but $d=O_t(1+g)$ qubits per copy coherently within width $W$ (Lemma~\ref{lem:memory-trial} in Appendix~\ref{app:lower}). We measure the remaining qubits in random Pauli bases and reconstruct the missing correlations between copies by classical postprocessing, as in randomized purity estimation~\cite{elben2019correlations,elben2023toolbox}. At fixed accuracy, this classical postprocessing incurs a sample overhead exponential in the number $d$ of remaining qubits per copy.

\section{Coherent control of causal order}
\label{sec:switch}
The lower bound in Theorem~\ref{thm:hierarchy} relies on a causal constraint, i.e., all quantum information needed to compare earlier and later copies must pass through a memory of at most $W-n$ qubits. To isolate the role of this constraint, we allow coherent control of the order of reset devices~\cite{chiribella2013computations,colnaghi2012programmable}. A control qubit places two orders of the same devices in quantum superposition, while the input copies arrive in the same order on both paths. We treat this control as an available higher-order operation and count only the external working qubits accessible to the learner.

\begin{figure}
\centering
\includegraphics[trim=1pt 1pt 1pt 1pt]{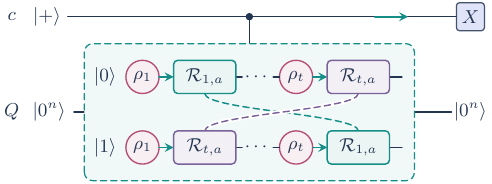}
\caption{\textbf{One input sequence, two reset orders.} Both paths load $\rho_1,\ldots,\rho_t$ into the same register $Q$ in the same order. For the subsystem $a$ shown here, $\pi_a=(1,t)$ interchanges the devices used after copies $1$ and $t$. Dashed curves connect occurrences of the same reset device on the two paths.}
\label{fig:resetorder}
\end{figure}

The circuit in Fig.~\ref{fig:resetorder} uses an $n$-qubit input register $Q$ and a single control qubit $c$ initialized in $\ket{+}$. Both paths load $\rho_1,\ldots,\rho_t$ in sequence and clear $Q$ after each copy. In each run, we sample the local permutations $\pi_a$ independently and uniformly. For each subsystem $a$, we use $t$ reset devices $\Rdev_{1,a},\ldots,\Rdev_{t,a}$, each once per path. On the $\ket{0}$ path, $\Rdev_{i,a}$ clears subsystem $a$ of copy $i$. On the $\ket{1}$ path, the same device clears subsystem $a$ of copy $\pi_a(i)$.

Although all reset devices perform the same clearing operation on a given subsystem, each transfers the incoming quantum information to its own inaccessible environment. The two orders therefore distribute the subsystems differently among these environments. Assuming that no separate record reveals when each device acts, the two joint environment states have overlap $z_\pi$. Measuring Pauli $X$ on $c$ then gives an outcome with mean $\operatorname{Re}z_\pi$. Subtracting its average over the permutations from one gives $E_t$.
\begin{theorem}\label{thm:reset-order}
Fix integers $p,t\geq2$. For an unknown $n$-qubit pure state divided into $p$ subsystems, the entanglement monotone $E_t$ can be estimated to additive error $\varepsilon$ with probability at least $2/3$ using $n+1$ external working qubits and $O(t/\varepsilon^2)$ copies with coherent control of reset order.
\end{theorem}

Theorem~\ref{thm:reset-order}, proved in Appendix~\ref{app:switch}, establishes the bound in the third row of Table~\ref{tab:hierarchy}. The exponential saving from coherently controlling the reset order alone highlights how causality limits quantum learning with finite memory.

\section{Memory requirements and multipartite entanglement structure}
\label{sec:lu}
Theorem~\ref{thm:hierarchy} links quantum memory to multipartite entanglement through the estimation of a particular monotone. A more general question is how the entanglement structure of a state determines the memory needed to recognize it.

We therefore consider a task about testing local unitary (LU) equivalence. Given a known pure reference $\ket{\varphi}$ and copies of an unknown $n$-qubit pure state $\ket{\psi}$, we want to decide whether the two states differ only by local changes of basis or remain at least $\delta$ apart in trace distance under every such change. We write $d_{\rm LU}(\ket{\psi},\ket{\varphi})=\min_U\sqrt{1-|\langle\psi|U|\varphi\rangle|^2}$, where $U=\bigotimes_a U_a$. We partition the $n$ qubits into $p\geq 2$ subsystems of fixed positive relative sizes, up to rounding. We keep the entanglement structure of the reference state fixed as $n$ grows by embedding it locally into the larger subsystems.

Since the permutation overlaps $z_\pi$ are invariant under local unitaries~\cite{leifer2004invariants}, a single mismatch rules out LU equivalence. Let $c(\pi)$ denote the minimum peak storage between arrivals needed to measure $z_\pi$ directly, in units of one copy (see Fig.~\ref{fig:eight} and Appendix~\ref{app:lu-upper}). For each $\delta$-far state $\ket{\chi}$, we seek the least costly permutation that distinguishes it from $\ket{\varphi}$. The highest such cost determines the memory threshold for constant-copy testing.

\begin{theorem}\label{thm:lu}
Fix the relative sizes of the subsystems, a pure reference state $\ket{\varphi}$ of fixed finite local ranks, and $0<\delta<1$. Define
\begin{equation}
b:=\max_{d_{\rm LU}(\ket{\chi},\ket{\varphi})\geq\delta}
\min_{\pi:z_\pi(\ket{\chi})\ne z_\pi(\ket{\varphi})}c(\pi),
\end{equation}
where $\ket{\chi}$ ranges over pure states of arbitrary finite local dimensions and $\pi$ ranges over tuples of local permutations on any finite number of copies. For all sufficiently large $n$, with $W\geq n$ working qubits and unlimited state resets in a definite causal order, the worst-case sample complexity of distinguishing $d_{\rm LU}(\ket{\psi},\ket{\varphi})=0$ from $d_{\rm LU}(\ket{\psi},\ket{\varphi})\geq\delta$ with success probability at least $2/3$ is
\begin{equation}
2^{\Theta(1+((1+b)n-W)_+)} .
\label{eq:lu-width}
\end{equation}
\end{theorem}

Thus, $bn$ qubits of memory between arrivals suffice for constant-copy testing, giving a total processor width of $(1+b)n$. Although defined through direct permutation measurements, $b$ governs the optimal sample complexity over all adaptive protocols with a definite causal order. Appendix~\ref{app:lu} provides the proof.

The memory threshold can change discontinuously with the distance $\delta$. This phenomenon is closely related to the quantum marginal problem. Low-order marginals may suffice to distinguish a reference state from all sufficiently distant states, even when they do not uniquely determine its LU orbit. As $\delta$ decreases, higher-order marginals can become necessary, increasing the memory required for testing. Consider, for example, a generic eight-qubit reference. Permutation overlaps of cost at most $1/8$ capture precisely the two-body marginals up to a common choice of local bases. When $\delta$ falls to the largest LU distance compatible with these marginals, the test must reject a state that shares them with the reference. The cost $b$ then jumps to the next possible value, $1/4$, at which the four-body marginals uniquely determine the reference among pure states~\cite{wyderka2017marginals,zhang2024marginals}.
Appendix~\ref{app:lu-generic} gives the proof of the following theorem.

\begin{theorem}\label{thm:lu-threshold}
Let $\ket{\varphi}$ be an eight-qubit pure reference, with each qubit embedded in a separate subsystem of $n/8+O(1)$ qubits. Let $\delta_\varphi$ be the maximum of $d_{\rm LU}(\ket{\chi},\ket{\varphi})$ over eight-qubit pure states $\ket{\chi}$ with the same two-body marginals as $\ket{\varphi}$. For Haar-almost every $\ket{\varphi}$, we have $0<\delta_\varphi<1$ and
\begin{equation}
 b(\ket{\varphi},\delta)=
 \begin{cases}
 1/4, & 0<\delta\leq\delta_\varphi,\\
 1/8, & \delta_\varphi<\delta<1.
 \end{cases}
\end{equation}
Therefore, the width needed for a constant number of copies jumps from $9n/8$ to $5n/4$, as $\delta$ decreases to $\delta_\varphi$.
\end{theorem}

\section{Discussion}
We have shown that causality gives rise to an exponential memory hierarchy in quantum learning even with unlimited state resets. For each fixed integer $k\geq3$, we exhibit a multipartite entanglement monotone that can be estimated at fixed accuracy with a constant number of copies using $kn$ qubits. Reducing the width to $\lfloor(k-\eta)n\rfloor$ qubits raises the cost to $2^{\Theta_k(\eta n)}$ copies for any fixed $0<\eta\leq1$. To isolate the role of causality, we allow coherent control of the reset order while keeping the input order fixed. This removes the separation between these widths, since just $n+1$ external qubits suffice to estimate the same monotone with a constant number of copies. With ordinary resets, we extend the hierarchy to a family of tests for recognizing multipartite entanglement structure up to local unitaries. It remains open whether some quantum properties exhibit an exponential memory hierarchy even with coherent control of the reset order. Another meaningful problem is to identify tests of quantum properties beyond entanglement that exhibit such a hierarchy under ordinary resets.

\begin{acknowledgments}
Zhenhuan Liu thanks Qi Ye for helpful discussions on quantum learning with limited memory. Yifan Tang acknowledges support from BMFTR (QuSol). Chang Liu acknowledges support from the Quantum Science and Technology--National Science and Technology Major Project under Grant No.~2024ZD0300500. We used ChatGPT (OpenAI, primarily GPT-6.3) to help develop proofs, check derivations, prepare figures, and draft and revise the manuscript. We take full responsibility for the results and their presentation.
\end{acknowledgments}

\bibliography{references}

\appendix
\section{Proof of Observation~\ref{obs:sequential}}
\label{app:prelim}
\begin{proof}[Proof of Observation~\ref{obs:sequential}]
We analyze the two circuits in Fig.~\ref{fig:sequential} at additive error $\varepsilon$ and failure probability at most $p_{\rm fail}$.

For the moment measurement, let $A^{(j)}=\bra{0}\omega_{cR}^{(j)}\ket{1}$ be the off-diagonal block of the joint state after $j$ copies. Initially $A^{(1)}=\rho/2$. Writing $S$ for the swap of $R$ and $Q$, a controlled swap followed by discarding $Q$ gives
\begin{equation}
 A^{(j+1)}
 =\tr_Q[(A^{(j)}\otimes\rho)S]
 =A^{(j)}\rho .
 \label{ap:moment}
\end{equation}
The last equality follows by expanding $S$ in matrix units. Thus $A^{(t)}=\rho^t/2$ for any input state $\rho$. The product of the $X$ and $O$ outcomes has mean $2\operatorname{Re}\tr(OA^{(t)})=\tr(O\rho^t)$ and lies in $[-1,1]$ when $\|O\|_\infty\leq1$. Hoeffding's inequality therefore gives a copy bound of $t\lceil 2\varepsilon^{-2}\ln(2/p_{\rm fail})\rceil$ at width $2n+1$.

For the Weyl--Heisenberg measurement, consider one site of an $n$-qudit input. Write $\zeta=e^{2\pi i/t}$, $X\ket{x}=\ket{x+1}$ and $Z\ket{x}=\zeta^x\ket{x}$, with arithmetic modulo $t$. The generalized Bell basis of Ref.~\cite{noller2026hierarchy} is
\begin{equation}
 \ket{B_{\ell,\mathbf u}}=
 \frac{1}{\sqrt t}\sum_{x=0}^{t-1}\zeta^{\ell x}
 \ket{x,x+u_2,\ldots,x+u_t}.
 \label{ap:bell}
\end{equation}
On this basis vector, subtracting $R$ from $Q$ at step $j$ leaves $Q$ in $\ket{u_j}$ and preserves the superposition over $x$. Applying the inverse Fourier transform to $R$ and measuring in the computational basis returns $\ell$. Each measurement of $Q$ commutes with all later gates, so these outcomes have the joint Bell distribution even for inputs entangled across sites. Reusing $Q$ keeps the width at $2n$ qudits.

Applying $(X^aZ^b)^{\otimes t}$ to Eq.~\eqref{ap:bell} gives the phase $\zeta^{b\sum_{j=2}^t u_j-a\ell}$. Multiplying these phases over the $n$ sites gives a unit-modulus random variable for each Weyl string $P$. Its mean on $\rho^{\otimes t}$ is $(\tr P\rho)^t$. If $\hat z_P$ is the empirical mean, our estimate of $|\tr P\rho|$ is $|\hat z_P|^{1/t}$. For $z,w\in\mathbb C$,
\begin{equation}
 \bigl||z|^{1/t}-|w|^{1/t}\bigr|\leq |z-w|^{1/t}.
\end{equation}
It suffices to estimate each complex mean to accuracy $\varepsilon^t$. Apply Hoeffding's inequality to its real and imaginary parts at tolerance $\varepsilon^t/\sqrt{2}$ and take a union bound over all $t^{2n}$ strings. Including the $t$ copies per run, it suffices to use
\begin{equation}
t\left\lceil4\varepsilon^{-2t}\ln(4t^{2n}/p_{\rm fail})\right\rceil
\end{equation}
copies. Setting $p_{\rm fail}=1/3$ gives the two bounds in Observation~\ref{obs:sequential}. The Weyl--Heisenberg protocol works for every fixed $t\geq2$. The restriction $4\nmid t$ in the Introduction concerns the lower bound for smaller batches~\cite{noller2026hierarchy}.
\end{proof}

\section{Quantum memory for local symmetry tests}
\label{app:hierarchy}

\subsection{Entanglement monotonicity}
\label{app:mono}

We first show that $E_t$ is an entanglement monotone for any $p,t\geq2$ and any partition. Write $P_a=\Pi_{\sym}^{(t)}(a)$ and $d_a=2^{n_a}$. We show that the joint acceptance probability $1-E_t$ is unchanged if we omit the projector on the subsystem being measured.

For any subsystem $b$, let $\ket{\Xi}=(\prod_{a\ne b}P_a)\ket{\Phi}$ with $\ket{\Phi}=\ket{\psi}^{\otimes t}$. This vector is invariant under simultaneous permutations of the copies, since all $P_a$ commute with them. It is also invariant under separate permutations on each tested subsystem. Undoing a simultaneous permutation on the tested subsystems therefore leaves a permutation on $b$ alone that fixes $\ket{\Xi}$. Consequently $P_b\ket{\Xi}=\ket{\Xi}$. For $\sigma=\tr_b\ket{\psi}\bra{\psi}$ this gives
\begin{equation}
 1-E_t(\psi)=\tr\left[
  \Big(\bigotimes_{a\ne b}P_a\Big)\sigma^{\otimes t}
 \right].
 \label{ap:omit}
\end{equation}

The Haar average of $(\ket{u_a}\bra{u_a})^{\otimes t}$ is the symmetric projector divided by its rank. The average has unit trace and commutes with the irreducible unitary action on this subspace. For independent Haar vectors and $\ket{u}=\bigotimes_{a\ne b}\ket{u_a}$ we obtain
\begin{equation}
 \begin{aligned}
 1-E_t(\psi)&=\mathcal N_b \E_u[(\bra{u}\sigma\ket{u})^t],\\
 \mathcal N_b&=\prod_{a\ne b}\binom{d_a+t-1}{t}.
 \end{aligned}
 \label{ap:haar}
\end{equation}

The expression in Eq.~\eqref{ap:haar} is convex in $\sigma$ because $x\mapsto x^t$ is convex for $x\geq0$. Refine a local measurement on $b$ to one Kraus operator per outcome. Write $p_i$ and $\ket{\psi_i}$ for the probabilities and pure conditional states, and $\sigma_i$ for their reductions on all subsystems other than $b$. Ignoring the outcome leaves their joint state unchanged, so $\sum_i p_i\sigma_i=\sigma$. Applying convexity to the acceptance probability gives
\begin{equation}
 \sum_i p_i E_t(\psi_i)\leq E_t(\psi).
 \label{ap:monotonicity}
\end{equation}
The subsystem omitted from the test can be chosen anew at each step, conditional on the entire classical history. Iterating this inequality proves monotonicity on average under local operations and classical communication.

Local isometries intertwine the copy permutations and preserve $E_t$. A product input passes every test. Conversely, if $E_t=0$ then a swap of the first two copies on any one subsystem fixes $\ket{\Phi}$. Its expectation equals the purity of that subsystem, so all single-subsystem reductions are pure and the input is a product.

For $t=2$, each $P_a$ averages the identity and a swap. A swap on the subset $S$ has expectation $\tr(\rho_S^2)$, so $1-E_2$ is the average purity over all subsets, including the empty and full sets. Thus $E_2$ is the full-set concentratable entanglement~\cite{beckey2021computable,foulds2024qudit} and equals $C_p^2/4$ for the multipartite concurrence $C_p$ of Ref.~\cite{carvalho2004decoherence}. For general $t$, applying the Haar identity to all subsystems expresses $1-E_t$ as the mean of $|\langle u|\psi\rangle|^{2t}$ over Haar product vectors, normalized to one on product states~\cite{sugita2003husimi}.

\subsection{Quantitative bounds and hard instances}
\label{app:sign}

We now specialize to the balanced partition of Theorem~\ref{thm:hierarchy} and make the dependence on accuracy and memory explicit.

\begin{appendixtheorem}[Quantitative form of Theorem~\ref{thm:hierarchy}]
\label{thm:hierarchy-precise}
Fix an integer $t\geq3$, put $\ell\coloneqq\lceil\log_2t\rceil$, and let $n\geq t\ell$. The known partition has $p=t$ subsystems of sizes $n_a$ differing by at most one qubit. Let $N_\varepsilon$ be the minimum worst-case number of copies of an unknown $n$-qubit pure state needed to estimate $E_t$ to additive error $\varepsilon$ with success probability at least $2/3$, using an integer width $W\geq n$ and unlimited state resets. Put $r\coloneqq\lfloor t/2\rfloor$, $h\coloneqq 2r(t-r)$ and $\varepsilon_t\coloneqq(t!)^{2-t}/(2t)^t$. Define the storage coefficient and the shortfall by
\begin{equation}
 \gamma_t\coloneqq h/(2t), g\coloneqq ((1+\gamma_t)n-W)_+ ,
\end{equation}
where $(x)_+\coloneqq\max\{x,0\}$. For $0<\varepsilon\leq\varepsilon_t$,
\begin{equation}
 \max\{t,a_t\cdot 2^{g/(h+1)}\}\leq N_\varepsilon
 \leq A_t\varepsilon^{-2}2^{2tg/\gamma_t},
 \label{ap:general}
\end{equation}
where $a_t,A_t>0$ depend only on $t$. The upper bound holds for all $0<\varepsilon<1$.
\end{appendixtheorem}

Figure~\ref{fig:eight} pairs every two copies once. For general $t$, one can realize this pairing by assigning the swap of $i$ and $j$ to subsystem $1+((i+j-2)\bmod t)$ for each $i<j$ and fixing unused positions. At each copy the incident swaps have distinct labels. After $j$ arrivals, $j(t-j)$ swaps cross the cut, with maximum $r(t-r)=h/2$. For equal blocks the peak retained width is therefore $(h/2)(n/t)=\gamma_t n$. The lower bound obtains the same coefficient from $h$ crossing edges, each contributing an inverse square root of a local dimension.

To relate the storage bound to $E_t$, we represent each tuple of permutations by a table. For $t'\geq1$ copies and $p$ subsystems, let $\pi=(\pi_1,\ldots,\pi_p)$ be a tuple of permutations of $\{1,\ldots,t'\}$. Place label $a$ in cell $(i,\pi_a(i))$ of a $t'\times t'$ table. The operator $V_\pi$ sends subsystem $a$ of copy $i$ to copy $\pi_a(i)$. Write $z_\pi(\psi)\coloneqq\bra{\psi}^{\otimes t'}V_\pi\ket{\psi}^{\otimes t'}$. Each subsystem label occurs once per row and column. For $t'=t$, expanding the projectors in Eq.~\eqref{eq:test} gives
\begin{equation}
 1-E_t(\psi)=\E_\pi \operatorname{Re}z_\pi(\psi),
 \label{ap:permutation-mean}
\end{equation}
where the $\pi_a$ are independent uniform permutations.

We use the same tables to construct two ensembles that are hard to distinguish. For the lower bound fix a $t\times t$ table with exactly one label per cell. For example, take $1+((i+j-2)\bmod t)$ in cell $(i,j)$. Figure~\ref{fig:eight} uses bitwise exclusive OR of $i-1$ and $j-1$ instead. Regard the cell as an edge $e=(L_i,R_j)$ of the complete bipartite graph with vertex set $\mathcal V\coloneqq\{L_1,\ldots,L_t,R_1,\ldots,R_t\}$. Its color is the subsystem $a$ in that cell. At every vertex $v$ there is a unique incident edge $e_a(v)$ of each color $a$.

In subsystem $a$, use $\ell$ qubits to give its $t$ edges distinct basis labels. The remaining qubits have dimension $D_a\coloneqq 2^{n_a-\ell}$, with $D_{\min}\coloneqq\min_a D_a=2^{\lfloor n/t\rfloor-\ell}$. For an edge $e$ of color $a$, let
\begin{equation}
 \ket{\chi_e}\coloneqq D_a^{-1/2}
 \sum_{u=1}^{D_a}e^{i\phi_{e,u}}\ket{e,u}.
 \label{ap:edge-state}
\end{equation}
Here $\ket{e,u}$ encodes the edge label and its internal coordinate $u$ in the computational basis. The phases $\phi_{e,u}$ are independent and uniform on $[0,2\pi)$. Draw them once and use the same phases in every copy. Define
\begin{equation}
\begin{aligned}
 \ket{v}&\coloneqq\bigotimes_{a=1}^t\ket{\chi_{e_a(v)}},\\
 \ket{\psi_{\nu,\phi}}&\coloneqq
 \frac{\nu\ket{L_1}+\sum_{v\in\mathcal V\setminus\{L_1\}}\ket{v}}
 {\sqrt{2t}}, \nu\in\{+1,-1\}.
\end{aligned}
\label{ap:sign-state}
\end{equation}
Each cell contributes the same vector to its row and column. Hence
\[
V_\pi|L_1\rangle\cdots|L_t\rangle
=|R_1\rangle\cdots|R_t\rangle.
\]
The corresponding cross term in \(z_\pi(\psi_{\nu,\phi})\) changes sign with \(\nu\).
Distinct vertices share at most one edge. Their product vectors are orthonormal because different labels of the same color are orthogonal. In the computational basis, the $t$ labels of a copy in the support determine a unique vertex. With $\rho_{\nu,\phi}\coloneqq\ket{\psi_{\nu,\phi}}\bra{\psi_{\nu,\phi}}$ and $N$ input copies, put
\begin{equation}
 A_\nu\coloneqq\E_\phi[\rho_{\nu,\phi}^{\otimes N}],
 \Delta_N\coloneqq A_{+}-A_{-} .
 \label{ap:sign-difference}
\end{equation}
We use $+$ and $-$ for $\nu=+1$ and $-1$, respectively.

\subsection{Four lemmas for Theorem~\ref{thm:hierarchy}}
\label{app:lower}

Lemma~\ref{lem:memory-cut} limits the information transmitted across a cut. Lemmas~\ref{lem:memory-sign} and~\ref{lem:memory-decomp} identify the signal and bound it at suitable cuts. Lemma~\ref{lem:memory-trial} gives the matching width threshold. Write $\|\cdot\|_1,\|\cdot\|_\infty$ for the trace and operator norms. Let $\Gamma_s$ transpose the first $s$ whole copies in the computational basis.

\begin{memorylemma}[Causal bound]\label{lem:memory-cut}
For any final event of a definite-order protocol of width $W$ on $N$ inputs, there is a single effect $0\leq F\leq I$ giving its probability $\tr(F\Omega)$ on a joint input $\Omega$. For every operator $Z$ on the inputs and every cut $1\leq s<N$,
\begin{equation}
 |\tr(FZ)|\leq 2^{W-n}\|Z^{\Gamma_s}\|_1.
 \label{ap:dual}
\end{equation}
For $N\geq2$, Eq.~\eqref{eq:causal-cuts} thus holds for every operator decomposition, including non-Hermitian summands.
\end{memorylemma}

\begin{memorylemma}[Visibility of the sign]\label{lem:memory-sign}
The two values $E_\nu\coloneqq E_t(\psi_{\nu,\phi})$ are independent of $\phi$ and satisfy
\begin{equation}
 E_{-}-E_{+}=\frac{4(t!)^2}{(2t)^t(t!)^t}=4\varepsilon_t .
 \label{ap:sign-gap}
\end{equation}
In any nonzero entry of $\Delta_N$, the ket and bra strings have equal counts of every coordinate $(e,u)$. Across the two strings combined, every vertex occurs an odd number of times. In particular, $\Delta_N=0$ for $N<t$.
\end{memorylemma}

\begin{memorylemma}[One cut per term]\label{lem:memory-decomp}
For $N\geq t$ there is a decomposition $\Delta_N=\sum_\alpha Z_\alpha$ with at most $N2^{4t}$ terms. Each term admits a cut $1\leq s_\alpha<N$ such that
\begin{equation}
 \|Z_\alpha^{\Gamma_{s_\alpha}}\|_1
 \leq 2N^hD_{\min}^{-h/2}.
 \label{ap:group-norm}
\end{equation}
\end{memorylemma}

\begin{memorylemma}[A single permutation]\label{lem:memory-trial}
Fix $\pi$ on $t$ copies, $|\eta|=1$ and an integer $0\leq m\leq n$. There is a trial that processes $m$ qubits of each copy coherently and returns a real $\widehat z$ satisfying
\begin{equation}
 \E\widehat z=\operatorname{Re}(\eta z_\pi(\psi)),
 |\widehat z|\leq 2^{t(n-m)} .
 \label{ap:single-trial}
\end{equation}
It consumes $t$ copies and uses at most $n+1+\lfloor\gamma_t m\rfloor$ qubits for $m>0$, and $n$ qubits for $m=0$.
\end{memorylemma}

\subsection{Proof of Theorems~\ref{thm:hierarchy} and~\ref{thm:hierarchy-precise}}

\begin{proof}[Proof of Theorems~\ref{thm:hierarchy} and~\ref{thm:hierarchy-precise}]
We first bound the number of copies needed to distinguish the two signs. For $0<\varepsilon\leq\varepsilon_t$, turn an estimator using at most $N$ copies into a test, discarding unused inputs. Report $+$ below the midpoint of $E_+$ and $E_-$. By Lemma~\ref{lem:memory-sign}, both values lie $2\varepsilon_t$ from the midpoint, so every accurate estimate identifies the sign. Averaging over $\phi$, the effect $F$ for reporting $+$ satisfies $\tr(FA_+)\geq2/3$ and $\tr(FA_-)\leq1/3$. Hence
\begin{equation}
 \tr(F\Delta_N)\geq 1/3 .
 \label{ap:sign-decision}
\end{equation}
Since $\Delta_N=0$ for $N<t$, we have $N\geq t$. Apply Lemma~\ref{lem:memory-cut} at the cut supplied for each summand by Lemma~\ref{lem:memory-decomp} to obtain
\begin{equation}
\begin{aligned}
 \tfrac13\leq|\tr(F\Delta_N)|
 &\leq 2^{W-n}(N2^{4t})\cdot 2N^hD_{\min}^{-h/2}\\
 &\leq C_t N^{h+1}2^{W-(1+\gamma_t)n},
\end{aligned}
\label{ap:sign-bound}
\end{equation}
where $C_t\coloneqq2^{4t+1+h(\ell+1)/2}$ suffices since $\lfloor n/t\rfloor\geq n/t-1$ and $h/(2t)=\gamma_t$. Each term uses one cut, so the memory dimension $2^{W-n}$ enters only once. Summing over the $N$ steps in Eq.~\eqref{ap:signed} gives a factor $N$. At a cut after $s$ copies, each of the $h/2$ matching pairs has at most $s(N-s)$ possible locations in its subsystem, giving at most $N^h$ choices in all. For $t=8$, the bound is $C_8N^{33}2^{W-3n}$. For $g>0$ this implies
\begin{equation}
 N\geq (3C_t)^{-1/(h+1)}2^{g/(h+1)} .
 \label{ap:lower-final}
\end{equation}
For $g=0$ use $N\geq t$. Thus we may take $a_t\coloneqq(3C_t)^{-1/(h+1)}$.

For the upper bound, we fit the trial of Lemma~\ref{lem:memory-trial} within width $W$ by measuring some qubits separately. The number $d$ of such qubits per copy and the number $m$ retained for coherent processing are
\begin{equation}
 d\coloneqq\min\{n,1+\lfloor g/\gamma_t\rfloor\},
 m\coloneqq n-d .
 \label{ap:width-choice}
\end{equation}
If $m>0$, then $\gamma_t d>g$, so $\gamma_t m<W-n$. Integrality gives $1+\lfloor\gamma_t m\rfloor\leq W-n$, including the control in Lemma~\ref{lem:memory-trial}. If $m=0$ the trial needs only $n$ qubits. Thus $W=n$ is covered, and $d=1$ suffices at or above the threshold.

In each trial independently sample $\pi$ as in Eq.~\eqref{ap:permutation-mean} and take $\eta=1$. Then $\E\widehat z=1-E_t$ and $|\widehat z|\leq 2^{td}$. By Hoeffding's inequality, one minus the sample mean achieves the target accuracy in $R=\lceil 2\cdot 4^{td}\varepsilon^{-2}\ln 6\rceil$ trials. Since $d\leq1+g/\gamma_t$,
\begin{equation}
 N_\varepsilon\leq tR\leq
 t(2\ln 6+1)4^t\varepsilon^{-2}2^{2tg/\gamma_t}.
\end{equation}
This proves Eq.~\eqref{ap:general} with $A_t\coloneqq t(2\ln 6+1)4^t$. At fixed $\varepsilon=\varepsilon_t$ these bounds give Eq.~\eqref{eq:hierarchy}, including bounded $g$ since $N_\varepsilon\geq t$. For $t=4(k-1)$ we recover the threshold $kn$ in Table~\ref{tab:hierarchy}.
\end{proof}

\subsection{Proof of Lemmas~\ref{lem:memory-cut}--\ref{lem:memory-trial}}
\label{app:proof_lemma_for_thm_1}

\begin{proof}[Proof of Lemma~\ref{lem:memory-cut}]
The probability of a final event is a positive linear functional on the input, bounded by one on states. Its effect $F$ includes the classical postprocessing and is independent of the cut. Split the inputs into a prefix $A$ of length $s$ and a suffix $B$. Immediately before the next arrival, the prefix can send forward a classical record $y$ and a register $M$ of dimension at most $D\coloneqq 2^{W-n}$, as in Fig.~\ref{fig:reset}. Pad $M$ to dimension $D$.

First take a finite record. Let $K_{y\lambda}:A\to M$ be the Kraus operators of the prefix instrument, with $\lambda$ indexing unobserved outcomes. Let $0\leq B_y\leq I_{MB}$ be the conditional effect of the remaining protocol on $M\otimes B$~\cite{chiribella2009networks,bisio2012memory}. Suppressing identity factors on $B$ gives
\begin{equation}
\begin{aligned}
 F&=\sum_{y,\lambda}K_{y\lambda}^\dagger B_y K_{y\lambda},\\
 \sum_{y,\lambda}K_{y\lambda}^\dagger K_{y\lambda}
 &= I_A.
\end{aligned}
\label{ap:instrument}
\end{equation}
Transpose the prefix~\cite{akresh2026partial}. At fixed suffix indices, $(K^\dagger R K)^{\intercal}=K^{\intercal}R^{\intercal}\overline K$ for the corresponding block $R$ on $M$, where the bar denotes entrywise conjugation. Thus, writing $\Gamma_M$ for transposition on $M$,
\begin{equation}
 F^{\Gamma_s}
 =\sum_{y,\lambda} K_{y\lambda}^{\intercal}
 B_y^{\Gamma_M}\overline{K}_{y\lambda}.
 \label{ap:move}
\end{equation}
Each block of $B_y$ in the basis of $M$ has operator norm at most one, since it is of the form $(\bra{i}\otimes I)B_y(\ket{j}\otimes I)$. For a unit vector $\ket{\zeta}=\sum_{i=1}^{D}\ket{i}\ket{\zeta_i}$ this gives
\begin{equation}
\begin{aligned}
 |\bra{\zeta}B_y^{\Gamma_M}\ket{\zeta}|
 &\leq\Big(\sum_i\|\zeta_i\|\Big)^2\\
 &\leq D\sum_i\|\zeta_i\|^2=D.
\end{aligned}
\end{equation}
Insert $-DI\leq B_y^{\Gamma_M}\leq DI$ into Eq.~\eqref{ap:move}. Since $\sum_{y,\lambda}K_{y\lambda}^{\intercal}\overline{K}_{y\lambda}=I_A$, we obtain $\|F^{\Gamma_s}\|_\infty\leq D$, independently of the number of records.

For arbitrary records, approximate each $B_y$ by its nearest element in a finite operator-norm $\xi$-net of effects on $M\otimes B$, breaking ties by a fixed ordering. Group records with the same representative. The event probability changes by at most $\xi$ on every state, because the branch probabilities sum to one. The effects thus converge in operator norm as $\xi\to0$, and partial transposition is continuous in finite dimensions.

Trace duality now gives $|\tr(FZ)|=|\tr(F^{\Gamma_s}Z^{\Gamma_s})|\leq D\|Z^{\Gamma_s}\|_1$. For $\sum_\alpha Z_\alpha$, apply the triangle inequality and minimize this bound separately for each $Z_\alpha$ to obtain Eq.~\eqref{eq:causal-cuts}.
\end{proof}

\begin{proof}[Proof of Lemma~\ref{lem:memory-sign}]
Varying $\phi$ applies local diagonal unitaries, preserving all permutation overlaps. Distinct vertices share at most one label, so tracing out any two subsystems kills every cross term. The signs therefore have identical two-subsystem marginals for $t\geq4$. For $t\geq3$, every bipartition of the prescribed subsystems has a side with at least two subsystems. Tracing out that side gives the same reduction, hence the same Schmidt spectrum for both signs.

The sign gap and the support of $\Delta_N$ follow from one counting rule. In a ket and a bra list of $t'$ vertices, let $\kappa_v$ be the ket count of $v$ minus its bra count. Only the two endpoints supply an edge label, so equal label multiplicities in the two lists imply
\begin{equation}
 \kappa_{L_i}+\kappa_{R_j}=0, (1\leq i,j\leq t).
 \label{ap:edge-balance}
\end{equation}
Thus $\kappa_{L_i}=\kappa$ and $\kappa_{R_j}=-\kappa$ for one integer $\kappa$. A term changes sign exactly when the total count of $L_1$ is odd. The sum and difference have the same parity, so $\kappa$ is then odd and every vertex has odd total count. In particular,
\begin{equation}
 2t'\geq\sum_{v\in\mathcal V}|\kappa_v|=2t|\kappa|\geq2t .
\end{equation}

We apply this count first to the overlaps in Eq.~\eqref{ap:permutation-mean}. Orthogonality forces matching labels in every nonzero term of a permutation overlap. Hence $t'<t$ cannot detect the sign. At $t'=t$, equality above forces each vertex to occur once, with the two lists enumerating opposite sides. The choice of side and the list orders give $2(t!)^2$ pairs. Each label occurs once per list, fixing one permutation per color, and all matched inner products equal one. Each pair contributes $2(2t)^{-t}$ to the difference of the two acceptance sums. Averaging over $(t!)^t$ tuples gives Eq.~\eqref{ap:sign-gap}.

The same count applies to $\Delta_N$ once we account for the phase average. For a computational basis entry $\ket{x}\bra{y}$ let $d_{e,u}$ be the ket count minus the bra count of $(e,u)$. Independence gives
\begin{equation}
 \E_\phi\exp\left(i\sum_{e,u}d_{e,u}\phi_{e,u}\right)
 =\prod_{e,u}\mathbf 1\{d_{e,u}=0\}.
\end{equation}
Summing $d_{e,u}=0$ over $u$ recovers Eq.~\eqref{ap:edge-balance} with $t'=N$. Subtraction in $\Delta_N$ removes even $\kappa$, leaving only the odd multiplicities above. Thus $N\geq t$ for any surviving entry.
\end{proof}

\begin{proof}[Proof of Lemma~\ref{lem:memory-decomp}]
For $N>t$ the sign may be carried by early or late copies. We first group entries by a cut, then show that each crossing edge forces a repeated coordinate after partial transposition.

To locate the cut, we track how the parities change as the copies arrive. For a matrix unit $\ket{x}\bra{y}$ let $S_j=S_j(x,y)$ be the set of vertices occurring an odd number of times in the first $j$ slots of $x$ and $y$ combined. A slot comprises one whole copy. Assign a fixed vertex to any invalid slot so that the rule acts on the entire basis. For a nonzero entry of $\Delta_N$, Lemma~\ref{lem:memory-sign} gives $S_0=\varnothing$ and $S_N=\mathcal V$. Reading two vertices at each step changes $|S_j|$ by $0$ or $\pm2$.

Put $H(S)=\mathbf 1\{|S|\geq2r\}$. Every nonzero entry satisfies
\begin{equation}
 \sum_{j=1}^N[H(S_j)-H(S_{j-1})]=H(S_N)-H(S_0)=1.
\end{equation}
For example, at $t=8$ a sequence of sizes $6,8,6,8$ contributes $+1,-1,+1$. The return to 6 cancels the first entrance. Identifying the first crossing would require checking all earlier prefixes. Each signed increment depends only on two consecutive prefixes. On entry take $s=j$ and on exit take $s=j-1$. Then $|S_s|=2r$, so $1\leq s<N$. If $S_s$ contains $b$ left and $c$ right vertices, the number of edges leaving it is
\begin{equation}
 b(t-c)+c(t-b)=h+\tfrac12(b-c)^2\geq h,
 \label{ap:cross-count}
\end{equation}
since $b+c=2r$.

Let $M_{j,S,T}$ keep just the entries for which $(S_{j-1},S_j)=(S,T)$ and set the others to zero. Applying the signed count to each entry gives
\begin{equation}
 \Delta_N=\sum_{j,S,T}[H(T)-H(S)]M_{j,S,T}(\Delta_N).
 \label{ap:signed}
\end{equation}
There are at most $N2^{4t}$ nonzero summands $Z_\alpha$, indexed by $\alpha=(j,S,T)$ with $1\leq j\leq N$ and $S,T\subseteq\mathcal V$. Each fixes $s$ and $S_s$.

We next show that selecting a summand does not increase the trace norm. Fix such a summand and write $M\coloneqq M_{j,S,T}$. For a vertex and a prefix let $U$ multiply each basis string by $(-1)^f$, where $f$ counts that vertex in the prefix of this string. The maps $Z\mapsto(Z\pm UZU)/2$ select even or odd combined counts. Both contract the trace norm by the triangle inequality and unitary invariance. Composing them for every vertex at both prefixes gives $M$. This entrywise filter commutes with diagonal multiplication on either side, and with $\Gamma_s$ because exchanging the ket and bra of a whole slot preserves every combined count.

We can now use the parity at the chosen cut to constrain the entries after partial transposition.  The edges of each color form a perfect matching. Since $|S_s|=2r$, an even number of edges of each color leave $S_s$. As $h$ is even, we can use $S_s$ alone to select a set $\mathcal C$ of $h$ edges counted in Eq.~\eqref{ap:cross-count} with an even number of each color. Say that $e$ repeats in a string if the same $(e,u)$ occurs before and after the cut. For $e\in\mathcal C$, exactly one endpoint is in $S_s$, so its combined prefix count is odd. Some $(e,u)$ therefore has unequal prefix counts. By Lemma~\ref{lem:memory-sign} the suffix has the opposite imbalance. A prefix ket excess pairs with a suffix bra excess, so after $\Gamma_s$ the coordinate repeats on the bra. The other sign of the imbalance gives a repetition on the ket.

\begin{figure}
\centering
\includegraphics[trim=1pt 1pt 1pt 1pt]{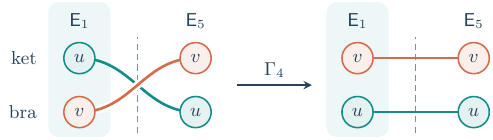}
\caption{\textbf{Partial transpose of a pending swap.} The pair $\mathsf{E}_1,\mathsf{E}_5$ crosses the cut in Fig.~\ref{fig:eight}. Lines join equal indices. Exchanging the shaded ket and bra indices turns the normalized swap into a rank-one operator, reducing its trace norm from $1$ to $1/D$.}
\label{fig:match}
\end{figure}

For example, let $N=t=8$, $8\mid n$ and $D=2^{n/8-3}$. Take the ket rows and bra columns in numerical order in Fig.~\ref{fig:eight}. The labels $(L_1,R_5)$ and $(L_5,R_1)$ occur once on each side and exchange positions between $\mathsf{E}_1$ and $\mathsf{E}_5$. Suppressing these fixed labels, phase averaging gives the swap factor shown in Fig.~\ref{fig:match}. The prefix transpose acts as follows.
\begin{equation}
 \frac1{D^2}\sum_{u,v=1}^D\ket{u,v}\bra{v,u}
 \xrightarrow{\Gamma_4}
 \frac1{D^2}\sum_{u,v=1}^D\ket{v,v}\bra{u,u}.
\end{equation}
The left side is a normalized swap with trace norm one. On the right, the two ket indices coincide, as do the two bra indices. The result is $\ket{\Omega_D}\bra{\Omega_D}/D$, where $\ket{\Omega_D}=D^{-1/2}\sum_u\ket{u,u}$. Figure~\ref{fig:match} shows how each of the two crossing edges contributes a factor $1/\sqrt D$ to the trace norm.

The count survives any reordering of the lists. Four past rows meet four future columns and four past columns meet four future rows. Each of the resulting 32 edges contributes $1/\sqrt D$, while every other edge gives $I/D$ up to relabeling. The number of list pairs depends only on $t$, so the triangle inequality gives
\begin{equation}
 \|\Delta_8^{\Gamma_4}\|_1
 \le C D^{-16}=2^{-2n+O(1)} .
\end{equation}
This example illustrates how the crossing edges in Fig.~\ref{fig:eight} give rise to the factor $2^{-2n}$ that offsets the memory factor in Eq.~\eqref{ap:dual}.

In Fig.~\ref{fig:match}, partial transposition produces one match across the cut on the ket and one on the bra. To see why matches must occur on both sides for general $N$, we count them separately in each subsystem. Let $2k_a$ be the number of edges of color $a$ in $\mathcal C$, so that $\sum_a k_a=h/2$.

Fix a nonzero entry $\ket{x}\bra{y}$ of $M(\Delta_N)$. For each coordinate $\omega=(e,u)$ in subsystem $a$, let $d_\omega$ be its prefix count in $x$ minus that in $y$. Since both prefixes have $s$ positions in this subsystem, summing over all its coordinates gives $\sum_\omega d_\omega=0$. Each of the $2k_a$ selected edges of color $a$ has odd combined prefix count and thus contributes at least one to $\sum_\omega|d_\omega|$. Hence
\[
 \sum_\omega(d_\omega)_+
 =\sum_\omega(-d_\omega)_+
 =\frac12\sum_\omega|d_\omega|
 \geq k_a.
\]

By Lemma~\ref{lem:memory-sign}, the suffix imbalance is $-d_\omega$. For $d_\omega>0$, we can pair $d_\omega$ occurrences of $\omega$ in the prefix of $x$ with as many in the suffix of $y$. Under $\Gamma_s$, these pairs become matches on the bra. Similarly, negative imbalances give matches on the ket. Since different coordinates occupy disjoint positions, both strings have at least $k_a$ disjoint matches across the cut in subsystem $a$. The matches need not involve the selected edges, and the two strings may realize them at different positions.

Let $P$ project onto the span of basis strings with at least $k_a$ such matches for every $a$, and put $Y=\Delta_N^{\Gamma_s}$. Since $M$ commutes with $\Gamma_s$,
\begin{equation}
 M(Y)=PM(Y)P.
 \label{ap:cover}
\end{equation}

This support condition relies on cancellation between the two signs in $\Delta_N$. Having established it, we can bound their contributions separately. Write $Y=Y_+-Y_-$, where
\begin{equation}
\begin{aligned}
 Y_\nu&=A_\nu^{\Gamma_s}\\
 &=\E_\phi\left[
 (\rho_{\nu,\phi}^{\intercal})^{\otimes s}
 \otimes\rho_{\nu,\phi}^{\otimes(N-s)}\right].
\end{aligned}
\end{equation}
Each $Y_\nu$ is a state because we transpose whole copies at fixed $\phi$. Since $M$ commutes with diagonal multiplication and contracts the trace norm,
\begin{equation}
\begin{aligned}
 \|M(Y)\|_1
 &=\|M(PYP)\|_1\leq\|PYP\|_1\\
 &\leq\sum_{\nu=\pm}\|PY_\nu P\|_1
 =\sum_{\nu=\pm}\tr(PY_\nu).
\end{aligned}
 \label{ap:projected-norm}
\end{equation}

To bound $\tr(PY_\nu)$, we sample a basis string from the diagonal of $Y_\nu$, which is unchanged by partial transposition. Conditional on the edge labels, Eq.~\eqref{ap:edge-state} makes the internal coordinates independent and uniform, even at repeated labels. A fixed pair of positions in subsystem $a$ matches with probability $1/D_a$ if the edge labels agree and zero otherwise. These probabilities multiply for any fixed collection of disjoint pairs.
In subsystem $a$ there are at most $[s(N-s)]^{k_a}$ ways to choose $k_a$ disjoint pairs across the cut. Put $p_*=s(N-s)/D_{\min}$. A union bound over the choices in all subsystems, followed by averaging over the edge labels, gives
\begin{equation}
 \tr(PY_\nu)\leq\prod_a p_*^{k_a}=p_*^{h/2}.
\end{equation}
Summing over the two signs in Eq.~\eqref{ap:projected-norm} yields
\begin{equation}
\begin{aligned}
 \|Z_\alpha^{\Gamma_s}\|_1=\|M(Y)\|_1
 &\leq 2p_*^{h/2}\\
 &\leq 2N^hD_{\min}^{-h/2},
\end{aligned}
 \label{ap:repeat-bound}
\end{equation}
where $s(N-s)\leq N^2/4$.

\end{proof}

\begin{proof}[Proof of Lemma~\ref{lem:memory-trial}]
Choose the same $m$ positions in every copy, with $m_a$ in subsystem $a$ and $\sum_a m_a=m$. We contract these positions coherently and estimate the remaining factor by Pauli sampling.

We first exploit the freedom to order the ket and bra copies independently. Let $\ket{\Phi}\coloneqq\ket{\psi}^{\otimes t}$ and let $U_\sigma$ send whole copy $i$ to slot $\sigma(i)$. For any two permutations $\sigma,\tau$ of the copies,
\begin{equation}
 \bra{\Phi}U_\tau^\dagger V_\pi U_\sigma\ket{\Phi}=z_\pi(\psi)
\end{equation}
because both whole-copy permutations fix $\ket{\Phi}$. Thus arrival $i$ can supply row $\sigma(i)$ on the ket and column $\tau(i)$ on the bra. Fix the orders before any measurement.

Give cell $(i,b)$ weight $w_{ib}=\sum_{a:\pi_a(i)=b}m_a$. All row and column sums are $m$. Let $I_{uv}$ be the weight in the intersection of the first $u$ rows and first $v$ columns. Starting at $I_{00}=0$, alternately add the row and the column that maximize the increase. This maintains $I_{uv}\geq muv/t$. Indeed the unused rows share weight $mv-I_{uv}$ in the chosen columns, so the best row gives
\begin{equation}
 I_{u+1,v}\geq I_{uv}+\frac{mv-I_{uv}}{t-u}
 \geq \frac{m(u+1)v}{t}.
\end{equation}
The column step is symmetric. After $j$ arrivals the number of unmatched bits in each direction is
\begin{equation}
 c_j\coloneqq jm-I_{jj}
 \leq mj(t-j)/t\leq\gamma_t m .
 \label{ap:open}
\end{equation}
The identity for $c_j$ holds in any order. The bound uses only nonnegative weights with equal row and column sums.

The two sets of $c_j$ unmatched bits can share a register because they index the rows and columns of one operator. The reordered permutation factors as
\begin{equation}
 U_\tau^\dagger V_\pi U_\sigma=V_{\rm sel}\otimes V_{\rm rem},
\end{equation}
where the two factors act on the selected and remaining positions, respectively. Suppose $m>0$. Prepare a control in $\ket{+}=(\ket{0}+\ket{1})/\sqrt2$. The $(0,1)$ block of the joint operator on the control and memory starts at $1/2$. Operations $U_0,U_1$ on the two paths send this block $B$ to $U_0BU_1^\dagger$. We can therefore reorder its ket and bra indices independently.

Follow a matrix unit $\ket{\mathbf x}\bra{\mathbf y}$ on the selected positions, with $\mathbf x,\mathbf y$ the two bit strings. At arrival $j$, append $m$ indices on each side. There are $I_{jj}-I_{j-1,j-1}=c_{j-1}+m-c_j$ newly completed pairs. Permute wires on the two paths to place each pair on one physical wire, then discard that wire. Each trace inserts $\tr(\ket{x}\bra{y})=\delta_{x,y}$. The unmatched ket and bra indices label the rows and columns of a single operator on $c_j$ qubits. In-place swaps and controlled swaps require no extra wires. The peak occurs as a copy arrives, at width at most $n+1+\max_{0\leq j<t}c_j$. Since $c_0=c_t=0$, the final block is the scalar $\bra{\mathbf y}V_{\rm sel}\ket{\mathbf x}/2$. By linearity, for any input operator $B_{\rm sel}$ on these positions this gives $\tr(V_{\rm sel}B_{\rm sel})/2$.

We recover the contribution of $V_{\rm rem}$ by sampling Pauli operators. For a single pair of qubits, the identity $\mathrm{SWAP}=\tfrac12\sum_{P\in\{I,X,Y,Z\}} P\otimes P$ illustrates the idea behind randomized purity estimation~\cite{elben2019correlations,elben2023toolbox}. Choose $P$ uniformly and measure it on the two qubits as they arrive. Twice the product of the outcomes is an unbiased estimate of the swap expectation. For a general permutation we combine these local outcomes with the coherent measurement in the same trial, preserving correlations between the two sets of qubits.

Put $q\coloneqq t(n-m)$. In the Pauli basis $\mathcal P_q\coloneqq\{I,X,Y,Z\}^{\otimes q}$, write
\begin{equation}
\begin{aligned}
 V_{\rm rem}&=\sum_{P\in\mathcal P_q}a_P P,\\
 a_P&\coloneqq 2^{-q}\tr(P^\dagger V_{\rm rem}).
\end{aligned}
\end{equation}
For $q=0$ the basis contains only $1$ and the empty product is $1$. Pauli orthogonality and unitarity give $\sum_P|a_P|^2=2^{-q}\tr(V_{\rm rem}^\dagger V_{\rm rem})=1$. Cauchy--Schwarz gives $L\coloneqq\sum_P|a_P|\leq\sqrt{4^q}=2^q$. Draw a nonzero coefficient with probability $|a_P|/L$ and set $\beta\coloneqq\eta a_P/|a_P|$. Measure the factors of $P$ as they arrive and let $b$ be the product of their signs, with identity factors contributing $+1$.

Apply phase $\beta$ on control path zero and measure Pauli $X$ on the control, obtaining $x\in\{-1,1\}$. For $m=0$, omit the control, set $V_{\rm sel}=1$ and use $x=\operatorname{Re}\beta$. The two measurements act on disjoint positions, but their outcomes may be correlated. To compute the mean of their product in the same trial, let $B_{\mathbf b}$ be the unnormalized state on the selected positions conditioned on Pauli outcomes $\mathbf b$. Weighting by their sign product $b=b(\mathbf b)$ inserts $P$,
\begin{equation}
 \sum_{\mathbf b} b(\mathbf b)B_{\mathbf b}=
 \tr_{\rm rem}\big[(I\otimes P)\ket{\Phi}\bra{\Phi}\big].
\end{equation}
For $m>0$ the $X$ mean is twice the real part of the final coherence. By linearity, in both cases
\begin{equation}
 \E[bx\mid P,\pi]=\operatorname{Re}\left[
 \beta\bra{\Phi}(V_{\rm sel}\otimes P)\ket{\Phi}\right].
\end{equation}
Since $|a_P|\beta=\eta a_P$, averaging over $P$ gives Eq.~\eqref{ap:single-trial} for $\widehat z=Lbx$ with $|\widehat z|\leq L\leq 2^q$. Taking $\eta=-i$ gives the imaginary part. The same trial works with any prescribed row and column orders and their corresponding $c_j$.
\end{proof}

The same hierarchy holds at a larger additive error for a single suitably chosen permutation. Label rows, columns and subsystems by an abelian group of order $t$ and give cell $(i,j)$ color $i+j$, as in Fig.~\ref{fig:eight} with bitwise addition modulo two. For this fixed $V_\pi$, an assignment of rows and columns that detects the sign in Appendix~\ref{app:sign} must preserve every color. In either orientation the two relabelings satisfy $f(i)+f'(j)=i+j$, hence $f(i)=i+c$ and $f'(j)=j-c$ for a common shift $c$. The $t$ shifts in each orientation give a gap of $4t/(2t)^t$ in $z_\pi$. The same binary test and the estimator with $\pi$ fixed therefore give Eq.~\eqref{ap:general} for this term up to error $t/(2t)^t$, a factor $t(t!)^{t-2}$ larger than $\varepsilon_t$. These are sufficient accuracies for our construction. Neither depends on $n$.

\section{Proof of Theorem~\ref{thm:reset-order}}
\label{app:switch}

Let $S_t$ be the permutation group on $t$ copies. For $\pi=(\pi_1,\ldots,\pi_p)\in(S_t)^p$, the two paths in Fig.~\ref{fig:resetorder} encode the overlap $z_\pi(\psi)=\bra{\Phi}V_\pi\ket{\Phi}$, where $\ket{\Phi}=\ket{\psi}^{\otimes t}$. Both paths call the sources in the same order. In slot $j$, the source $\Sdev_j$ prepares $\ket{\psi}$ in $Q$. Both paths then clear all subsystems in order $a=1,\ldots,p$, including in the last slot. The control $c$ selects the reset device for subsystem $a$ according to
\begin{equation}
 \begin{cases}
  \Rdev_{j,a} & \text{on path }0,\\
  \Rdev_{\pi_a^{-1}(j),a} & \text{on path }1 .
 \end{cases}
\end{equation}
Thus device $\Rdev_{i,a}$ acts on copy $i$ on path zero and on copy $\pi_a(i)$ on path one. Each device acts once per path. Its environment is indexed by the device itself, with no separate record of the time of use.

\begin{orderlemma}[Coherent use of the devices]\label{lem:order-channel}
Number the $L=t(1+p)$ devices and let $A_{d,\mu_d}$ be the Kraus operators of device $d$ on $Q$, extended by identities as needed. For a common list $\mu=(\mu_1,\ldots,\mu_L)$, write $A^{(b)}_k(\mu)=A_{d,\mu_d}$ when device $d$ acts at step $k$ of path $b$. The operators
\begin{equation}
\begin{aligned}
 K_{b,\mu}&\coloneqq A^{(b)}_L(\mu)\cdots A^{(b)}_1(\mu),\\
 K_\mu&\coloneqq\sum_{b=0}^1\ket{b}\bra{b}_c\otimes K_{b,\mu}
\end{aligned}
\label{ap:switchkraus}
\end{equation}
define a trace-preserving channel on $cQ$ independent of the Kraus representations of the devices.
\end{orderlemma}

\begin{orderlemma}[Control coherence]\label{lem:order-overlap}
Start in $\ket{+}_c\ket{0^n}_Q$, with $\ket{+}\coloneqq(\ket{0}+\ket{1})/\sqrt2$. After the above channel, $Q$ is blank and the reduced control state $\rho_c$ obeys
\begin{equation}
 \bra{0}\rho_c\ket{1}=\tfrac12 z_\pi(\psi).
 \label{ap:order-overlap}
\end{equation}
\end{orderlemma}

\begin{proof}[Proof of Theorem~\ref{thm:reset-order}]
Sample $\pi$ uniformly from $(S_t)^p$ and measure $X$ on $c$. By Lemma~\ref{lem:order-overlap}, the outcome $x\in\{-1,1\}$ has conditional mean $\operatorname{Re}z_\pi(\psi)$. Hence $\E[1-x]=E_t(\psi)$ by Eq.~\eqref{ap:permutation-mean}. Since $1-x\in[0,2]$, Hoeffding's inequality bounds the failure probability of its mean over $R$ independent trials by $2e^{-R\varepsilon^2/2}$. Thus $t\lceil2\varepsilon^{-2}\ln6\rceil$ copies suffice. The channel in Eq.~\eqref{ap:switchkraus} sums over its internal indices. Only $cQ$ counts toward the external width of $n+1$ qubits.
\end{proof}

\begin{proof}[Proof of Lemma~\ref{lem:order-channel}]
In a dilation, use one environment per device. Both paths then have the same environment basis $\ket{\mu}$, so tracing it out gives Eq.~\eqref{ap:switchkraus}. Channel composition on each path gives $\sum_\mu K_{b,\mu}^\dagger K_{b,\mu}=I_Q$. Orthogonality of the control projectors now gives $\sum_\mu K_\mu^\dagger K_\mu=I_{cQ}$.

Every Kraus representation is an isometric mixing of a minimal one. Since device $d$ occurs once on each path, such a mixing acts on the same index $\mu_d$ in both branches of $K_\mu$. It therefore leaves the channel unchanged.
\end{proof}

\begin{proof}[Proof of Lemma~\ref{lem:order-overlap}]
Use source Kraus operators $\ket{\psi}\bra{y}$ for $n$-bit strings $y$. Each source receives a blank register, so only $y=0^n$ contributes. For $\Rdev_{i,a}$ use $\ket{0^{n_a}}\bra{x_{i,a}}$ with $x_{i,a}\in\{0,1\}^{n_a}$.

Order the reset environments by device $(i,a)$. On path zero they receive $\ket{\Phi}$. On path one, subsystem $a$ of copy $j$ goes to device $(\pi_a^{-1}(j),a)$, so they receive $V_\pi^\dagger\ket{\Phi}$. Both paths leave $Q$ blank. Omitting the common blank registers, the joint state is
\begin{equation}
 \frac{\ket{0}_c\ket{\Phi}+\ket{1}_c V_\pi^\dagger\ket{\Phi}}{\sqrt2}.
\end{equation}
Tracing out the environments gives
\begin{equation}
 \bra{0}\rho_c\ket{1}
 =\tfrac12\bra{\Phi}V_\pi\ket{\Phi}
 =\tfrac12 z_\pi(\psi).
\end{equation}
This proves Eq.~\eqref{ap:order-overlap}.
\end{proof}

\section{Memory for recognizing multipartite entanglement structure}
\label{app:lu}

We first prove Theorem~\ref{thm:lu} by relating permutation costs to the sample complexity of LU equivalence testing. We then prove Theorem~\ref{thm:lu-threshold} by connecting low-cost permutation overlaps to reduced states of generic eight-qubit references. Finally, we evaluate the memory threshold for the negative-sign state of Appendix~\ref{app:sign} and recover the width threshold of Theorem~\ref{thm:hierarchy}.

\subsection{Proof of Theorem~\ref{thm:lu}}
\label{app:lu-upper}

Fix the pure reference $\ket{\varphi}$ and the promise distance $0<\delta<1$ of Theorem~\ref{thm:lu}. Write $n_a=\lambda_a n+O(1)$, where $\sum_a\lambda_a=1$ and, after relabeling, $\lambda_1\geq\cdots\geq\lambda_p>0$. We compare states of different local dimensions by padding them with zeros in common local spaces. The reference has fixed finite local ranks.

Use the permutation tables of Appendix~\ref{app:sign} with $m$ copies. A link of color $a$ joins ket slot $i$ to bra slot $\pi_a(i)$. Independent row and column reorderings preserve $z_\pi(\chi)=\bra{\chi}^{\otimes m}V_\pi\ket{\chi}^{\otimes m}$ because both lists consist of identical copies. Write $G$ for an ordered table and $z_G$ for its overlap.

At cut $j$, let $h_a^G(j)$ count links of color $a$ from the first $j$ rows to the last $m-j$ columns. The opposite direction has the same count because every row and column carries $a$ once. Put $\mathbf h^G(j)\coloneqq(h_a^G(j))_a$ and $w(\mathbf h)\coloneqq\sum_a\lambda_a h_a$. Appendix~\ref{app:proof_lemma_for_thm_1} stores both directions in the same register. Hence the optimal peak storage of this direct contraction, in units of one copy, is
\begin{equation}
 c(\pi)\coloneqq\min_{G}\max_{0\leq j\leq m}w(\mathbf h^G(j)),
 \label{ap:lu-cost}
\end{equation}
where $G$ ranges over all row and column orders of the table.

Let $b$ be the maximum in Theorem~\ref{thm:lu}, taken over all finite local dimensions and with no bound on $m$. Set $g\coloneqq((1+b)n-W)_+$ and let $N_*$ be the minimum worst-case number of copies in that theorem. We prove that, for all sufficiently large $n$ and integer $W\geq n$,
\begin{equation}
 \max\{2,c_0\cdot 2^{g/q}\}\leq N_*\leq C_0\cdot 2^{C_1g},
 \label{ap:lu-quant}
\end{equation}
for positive constants $c_0,C_0,C_1,q$ independent of $n,W$. The first two lemmas give a finite test. The next two bound the distinguishing power of any adaptive protocol.

\begin{orbitlemma}[Uniform separation]\label{lem:lu-finite}
The minimum and maximum defining $b$ are attained and $\lambda_2\leq b<\infty$. There are a finite list $\mathcal L$ of permutations of cost at most $b$ and a number $\xi>0$ such that every pure state $\ket{\chi}$ with $d_{\rm LU}(\ket{\chi},\ket{\varphi})\geq\delta$ satisfies
\begin{equation}
 \max_{\pi\in\mathcal L}|z_\pi(\chi)-z_\pi(\varphi)|\geq\xi .
\end{equation}
The same list and gap work in all local dimensions.
\end{orbitlemma}

\begin{orbitlemma}[Measuring a finite list]\label{lem:lu-estimation}
For a fixed finite list of cost at most $b$ and fixed $\xi>0$, a width-$W$ protocol estimates all its complex overlaps to absolute error $\xi/3$ with joint success probability at least $2/3$ using $2^{O(1+g)}$ copies.
\end{orbitlemma}

For the lower bound write $d_a\coloneqq2^{n_a}$ and $d_*\coloneqq\min_a d_a$. Allow site $a$ to carry $m_a$ registers of dimension $d_a$, where $0\leq m_a\leq N$, and put $\mathbf m\coloneqq(m_1,\ldots,m_p)$, $D_{\mathbf m}\coloneqq\prod_a d_a^{m_a}$. Let $\mathcal T_{\mathbf m}(A)$ be the average of $UAU^\dagger$ over $U=\bigotimes_a U_a^{\otimes m_a}$ with independent Haar unitaries $U_a$. For $\pi\in\prod_a S_{m_a}$, let $P_\pi$ permute the registers at each site in the convention of $V_\pi$. An empty list has just the identity permutation. Define
\begin{equation}
 \mathcal W_{\mathbf m}(A)\coloneqq
 \frac{1}{D_{\mathbf m}}\sum_\pi\tr(P_\pi A)P_\pi^\dagger .
 \label{ap:lu-sum}
\end{equation}

\begin{orbitlemma}[A normalized permutation sum]\label{lem:lu-twirl}
Set $\eta_N\coloneqq pN(N-1)/(2d_*)$. Every operator $A$, including a non-Hermitian one, satisfies
\begin{equation}
\begin{aligned}
 \|\mathcal W_{\mathbf m}(A)\|_1
 &\leq e^{\eta_N}\|A\|_1,\\
 \|\mathcal W_{\mathbf m}(A)-\mathcal T_{\mathbf m}(A)\|_1
 &\leq(e^{\eta_N}-1)\|A\|_1 .
\end{aligned}
\label{ap:lu-twirl-bound}
\end{equation}
\end{orbitlemma}

For two fixed pure states $\ket{\chi_0},\ket{\chi_1}$ padded into the physical spaces let $\rho_\ell\coloneqq\ket{\chi_\ell}\bra{\chi_\ell}$ for $\ell=0,1$. With $\mathbf N\coloneqq(N,\ldots,N)$ write $\Omega_\ell\coloneqq\mathcal T_{\mathbf N}(\rho_\ell^{\otimes N})$ and $\widetilde\Omega_\ell\coloneqq \mathcal W_{\mathbf N}(\rho_\ell^{\otimes N})$. In particular,
\begin{equation}
 \widetilde\Omega_\ell=\sum_G z_G(\chi_\ell)D_G,
 \label{ap:lu-wick}
\end{equation}
where $D_G\coloneqq V_G^\dagger/2^{nN}$ and $V_G$ is the permutation operator associated with $G$. Each tuple of permutations of $N$ slots occurs once in the given time order. Let $\Gamma_s$ transpose the first $s$ whole copies.

\begin{orbitlemma}[Grouping at a time cut]\label{lem:lu-group}
Suppose $z_\pi(\chi_0)=z_\pi(\chi_1)$ for every length and every $c(\pi)<b_0$, where $b_0>0$ is fixed. For $2\leq N\leq d_*^{1/4}$ there is a decomposition $\widetilde\Omega_0-\widetilde\Omega_1=\sum_\alpha Z_\alpha$ with at most $C N^{q_0}$ terms. Each term has a cut $1\leq s_\alpha<N$ satisfying
\begin{equation}
 \|Z_\alpha^{\Gamma_{s_\alpha}}\|_1\leq C\cdot 2^{-b_0 n}.
\end{equation}
Here $C,q_0>0$ are independent of $N,n,W$.
\end{orbitlemma}

\begin{proof}[Proof of Theorem~\ref{thm:lu}]
For the upper bound, estimate the overlaps in the list from Lemma~\ref{lem:lu-finite} using Lemma~\ref{lem:lu-estimation}. Accept if every estimate lies within $\xi/2$ of its reference value. On the joint success event, LU invariance bounds all deviations by $\xi/3$ in the reference orbit, whereas some deviation is at least $2\xi/3$ for a $\delta$-far state.

For the lower bound, we choose a pair of states that agree on all overlaps of cost below $b$. Take $\ket{\chi_0}=\ket{\varphi}$ and choose a maximizer $\ket{\chi_1}$ from Lemma~\ref{lem:lu-finite}. Both fit the physical spaces for all sufficiently large $n$. The hypotheses of Lemma~\ref{lem:lu-group} hold with $b_0=b$. Drawing the local bases once and using them on all copies preserves each promise. Thus the acceptance effect $F$ of a successful protocol must obey $\tr[F(\Omega_0-\Omega_1)]\geq1/3$. One copy cannot suffice, since both one-copy averages are $I/2^n$.

For any pair as in Lemma~\ref{lem:lu-group} and $2\leq N\leq d_*^{1/4}$, apply Eq.~\eqref{eq:causal-cuts} to the decomposition of $\widetilde\Omega_0-\widetilde\Omega_1$. Each of the two replacements costs at most $e^{\eta_N}-1$ in trace norm by Lemma~\ref{lem:lu-twirl}. Since $0\leq F\leq I$,
\begin{equation}
\begin{aligned}
 &|\tr[F(\Omega_0-\Omega_1)]|\\
 &\leq 2(e^{\eta_N}-1)
  +2^{W-n}\sum_\alpha\|Z_\alpha^{\Gamma_{s_\alpha}}\|_1\\
 &\leq O(N^2/d_*)+C' N^{q_0}2^{W-(1+b_0)n}.
\end{aligned}
\label{ap:lu-gap}
\end{equation}
For $N\leq d_*^{1/4}$ the first term is $O(d_*^{-1/2})=o(1)$. For our pair, if $g>0$ the second term $C'N^{q_0}2^{-g}$ must therefore be at least $1/6$ for large $n$. If $N>d_*^{1/4}$, then $N>2^{\lambda_p n/4-O(1)}$ and $g\leq bn$. Taking $q=\max\{q_0,4b/\lambda_p\}$ covers both regimes. Together with $N\geq2$ this proves Eq.~\eqref{ap:lu-quant} and hence Eq.~\eqref{eq:lu-width}.
\end{proof}

\begin{proof}[Proof of Lemma~\ref{lem:lu-finite}]
We begin by placing both states in the same local spaces. Padding preserves every overlap and the LU distance. For the latter, compress each enlarged unitary to the original common local space. The resulting contraction is a convex combination of unitaries, as follows by expressing its diagonal singular-value matrix as a mixture of diagonal sign matrices. Multilinearity bounds the padded overlap by the original maximum. Extending the original unitaries gives the reverse inequality.

In fixed dimensions the overlaps separate LU orbits~\cite{leifer2004invariants}. Indeed, by Schur--Weyl duality, the local Haar averages of the $m$-copy projectors lie in the span of local copy permutations. If all overlaps agree, the difference of the averages is orthogonal to that span, hence zero. Evaluating both averages on $\ket{\chi}^{\otimes m}$ gives
\begin{equation}
 \E_U|\bra{\chi}U\ket{\chi}|^{2m}
 =\E_U|\bra{\chi}U\ket{\varphi}|^{2m},
\end{equation}
where $U$ is a product of independent Haar unitaries. Taking $m$th roots and sending $m$ to infinity gives the maxima of the two squared overlaps, since Haar measure has full support. The first is one, proving LU equivalence. Thus every $\delta$-far state $\chi$ has a separating permutation. Its least separating cost $f(\chi)$ exists because only finitely many sums $\sum_a\lambda_a k_a$ with nonnegative integers $k_a$ lie below any fixed bound.

To maximize $f$ over all local dimensions, we reduce the problem to a compact set of bounded ranks. To do so, first construct a distant state with $f\geq\lambda_2$. Append to $\varphi$ a maximally entangled pair of rank $D$ at sites $1,2$. Across site $1$ versus the rest, the enlarged state's squared Schmidt coefficients are at most $1/D$. Its squared overlap with any LU image of $\varphi$ is at most $r_0/D$, where $r_0$ is the rank of the reference reduction at site $1$. Choose $D$ so that $r_0/D\leq1-\delta^2$. Below cost $\lambda_2$, sites $1,2$ have only self-loops in an optimal ordering, so the extra pair always contributes one.

Choose $r$ bounding the local ranks of both states. At each site $a>1$, a $k$-cycle on that site alone measures $\tr(\rho_a^k)$ for the single-site reduction $\rho_a$. Ordering its slots consecutively costs at most $\lambda_a\leq\lambda_2$. Matching these moments for $1\leq k\leq r+1$ forces the elementary symmetric polynomial $e_{r+1}$ of the eigenvalues to vanish by Newton's identities. Positivity gives rank at most $r$. Purity then bounds the rank at site $1$ by $r^{p-1}$.

It suffices, then, to consider local dimensions
\begin{equation}
 R_1=r^{p-1}, R_2=\cdots=R_p=r .
\end{equation}
Any state that cannot be embedded in these spaces is separated by a cycle of cost at most $\lambda_2$. Within these spaces the $\delta$-far states form a compact set containing our witness. The function $f$ is upper semicontinuous on this set. Indeed, $f(\chi)<c$ holds exactly when some overlap of cost below $c$ differs from its reference value, an open condition. Thus $f$ attains a maximum $b\geq\lambda_2$, which is also its maximum over all finite dimensions.

We now use compactness to obtain a finite list and show that its separation gap persists in larger dimensions. The separating sets of cost at most $b$ cover this compact set. Take a finite subcover and add the cycle tests to obtain $\mathcal L$. If there were no uniform gap, a sequence of $\delta$-far states would match every listed value with vanishing error. At each $a>1$, Newton's identities give $e_{r+1}\to0$. The mass $\tau_a$ outside the largest $r$ eigenvalues satisfies
\begin{equation}
 \tau_a^r\leq(r+1)! e_{r+1}.
\end{equation}
The right side is the probability of distinct labels in $r+1$ independent draws from the spectrum. After the first draw, at most $r$ labels are excluded at each step, leaving probability at least $\tau_a$ of a new label.

Project each $a>1$ onto its leading $r$ eigenvectors. These commuting projections lose at most $\sum_{a>1}\tau_a=o(1)$ in squared norm. The normalized projection therefore lies $o(1)$ away in trace distance and fits the fixed space. This changes the LU distance by $o(1)$ by the triangle inequality and each listed overlap by $o(1)$ since $\|\rho^{\otimes m}-\sigma^{\otimes m}\|_1\leq m\|\rho-\sigma\|_1$ for states $\rho,\sigma$. A convergent subsequence in the fixed space now gives a $\delta$-far limit matching the entire list, contradicting the cover.
\end{proof}

\begin{proof}[Proof of Lemma~\ref{lem:lu-estimation}]
Choose orders attaining Eq.~\eqref{ap:lu-cost}. At each cut the pending qubits number $\sum_a n_a h_a^G(j)\leq bn+C$, where one constant $C\geq0$ covers rounding for the finite list. Reserve $n$ incoming qubits and one control.

For $W>n$, set $k=\lceil g+C+1\rceil$. If $k\leq\min_a n_a$, measure $k$ positions per site separately in each copy. At any nonempty cut this saves $k\sum_a h_a^G(j)\geq k$ qubits, leaving at most $bn+C-k\leq W-n-1$ pending. An empty cut needs only the control. If $k>\min_a n_a$ or $W=n$, measure all positions separately without a control. Then $n=O(1+g)$ by $\lambda_p>0$ in the first case and $g=bn\geq\lambda_2 n$ in the second.

For a fixed table of length $m$, the total number $q'$ of positions measured separately is therefore $O(1+g)$. The construction in Appendix~\ref{app:proof_lemma_for_thm_1}, with the chosen orders, yields a real unbiased estimator for either component of $z_\pi$, bounded in modulus by $2^{q'}$. Use phases $1$ and $-i$ for the real and imaginary parts. Hoeffding's inequality at componentwise tolerance $\xi/(3\sqrt2)$ and a union bound over the finite list give the claimed cost, including the $m$ copies per trial.
\end{proof}

\begin{proof}[Proof of Lemma~\ref{lem:lu-twirl}]
Set $R_{\mathbf m}\coloneqq\mathcal W_{\mathbf m}(I)$. We claim the exact identity
\begin{equation}
 \mathcal W_{\mathbf m}(A)=\mathcal T_{\mathbf m}(A)R_{\mathbf m}.
 \label{ap:lu-factor}
\end{equation}
Each $P_\pi$ commutes with the averaged unitaries, so $\mathcal W_{\mathbf m}\mathcal T_{\mathbf m}=\mathcal W_{\mathbf m}$. By Schur--Weyl duality it suffices to check the identity on the permutations $P_\sigma$ spanning the range of $\mathcal T_{\mathbf m}$. In Eq.~\eqref{ap:lu-sum} set $\tau=\pi\sigma$. Then $P_\pi^\dagger=P_\sigma P_\tau^\dagger$, giving $\mathcal W_{\mathbf m}(P_\sigma)=P_\sigma R_{\mathbf m}$.

The identity permutation contributes $I$ to $R_{\mathbf m}$. Writing $\#(\tau_a)$ for the number of cycles, including fixed points, gives $\tr P_\tau=\prod_a d_a^{\#(\tau_a)}$. Thus
\begin{equation}
\begin{aligned}
 \|R_{\mathbf m}-I\|_\infty
 &\leq\sum_{\tau\ne\mathrm{id}}\frac{\tr P_\tau}{D_{\mathbf m}}\\
 &=\prod_a\prod_{j=0}^{m_a-1}(1+j/d_a)-1\\
 &\leq e^{\eta_N}-1 .
\end{aligned}
\end{equation}
The product follows by adding one element to a permutation on $j$ letters. It either forms a new cycle or is inserted after one of the $j$ existing letters. Finally $\|\mathcal T_{\mathbf m}(A)\|_1 \leq\|A\|_1$ by unitary averaging. Apply $\|AB\|_1\leq\|A\|_1\|B\|_\infty$ in Eq.~\eqref{ap:lu-factor} with $B=R_{\mathbf m}$ or $R_{\mathbf m}-I$.
\end{proof}

\begin{proof}[Proof of Lemma~\ref{lem:lu-group}]
We locate the transitions across the threshold $b_0$ by a telescoping sum. This leaves both sides of each transition free to be summed by Lemma~\ref{lem:lu-twirl} before taking norms.

To derive the telescoping sum, we express each overlap as a sequence of partial contractions. Fix an ordered table $G$ and abbreviate $\mathbf h(i)=\mathbf h^G(i)$. For each site choose a fixed logical subspace of dimension $r_a$ containing the local supports of both states. After slot $i$, the contraction of the first $i$ copies of $\rho_\ell$ leaves $h_a(i)$ ket and $h_a(i)$ bra indices open at site $a$. The space for a list of counts $\mathbf h$ is
\begin{equation}
 \mathcal K_{\mathbf h}\coloneqq
 \bigotimes_a\bigl(\mathbb C^{r_a}\otimes
              \overline{\mathbb C^{r_a}}\bigr)^{\otimes h_a}.
\end{equation}
Order the open indices of each kind by their slot of origin. A step $T_{\ell,i}:\mathcal K_{\mathbf h(i-1)}\to \mathcal K_{\mathbf h(i)}$ inserts $\rho_\ell$, traces within-slot links and contracts each newly completed pair. Other indices pass through or remain open. The product of all steps, starting from $1\in\mathcal K_{\mathbf 0}=\mathbb C$, gives $z_G(\chi_\ell)$.

Allow independent reorderings of open ket and bra indices at each site. The adjoint of a step is then an allowed reverse step. Indeed, reverse the connections and exchange the fresh ket and bra indices. The tensor is unchanged because $\overline{(\rho_\ell)_{uv}}=(\rho_\ell)_{vu}$. At a site without a self-loop, if the step closes $k$ old ket and $l$ old bra indices, it leaves $1-l$ fresh ket and $1-k$ fresh bra indices open. These are precisely the indices closed in reverse. A self-loop stays a self-loop.

We use this reversibility to show that steps between two low counts cancel in the difference of the overlaps. Run the two contractions together on $\mathcal K_{\mathbf h}\oplus\mathcal K_{\mathbf h}$, with $T_i=T_{0,i}\oplus T_{1,i}$. At $\mathbf h=\mathbf0$ put $e_\pm=(1,\pm1)^{\intercal}$. Then $e_-^\dagger T_N\cdots T_1 e_+=z_G(\chi_0)-z_G(\chi_1)$.

Call $\mathbf h$ low if $w(\mathbf h)<b_0$ and high otherwise. For low $\mathbf h$, let $\Pi_{\mathbf h}$ project orthogonally onto the span of vectors obtained from $e_+$ by all sequences of steps ending at $\mathbf h$ and staying low throughout. Allow sequences of arbitrary finite length, including the empty sequence. Every such sequence ending at $\mathbf0$ is a closed table of cost below $b_0$, so the two overlaps agree. Thus $\Pi_{\mathbf0}$ projects onto $\mathbb C e_+$. At high counts set $\Pi_{\mathbf h}=0$.

For a step from $\mathbf h$ to $\mathbf h'$ define
\begin{equation}
 J_i=T_i\Pi_{\mathbf h}-\Pi_{\mathbf h'}T_i .
\end{equation}
When both counts are low, $T_i$ maps the first span into the second, and the allowed reverse step $T_i^\dagger$ maps the second back into the first. Thus $T_i$ also maps the orthogonal complements into one another. It follows that $J_i=0$ on the whole space, even if an earlier count was high. When both counts are high, $J_i=0$ by definition.

Write $T_{>i}=T_N\cdots T_{i+1}$ and $T_{<i}=T_{i-1}\cdots T_1$, with empty products equal to identities. Since $\Pi_{\mathbf0}e_+=e_+$ and $e_-^\dagger\Pi_{\mathbf0}=0$, the sum telescopes to
\begin{equation}
 z_G(\chi_0)-z_G(\chi_1)
 =\sum_{i=1}^{N}e_-^\dagger T_{>i}J_i T_{<i}e_+ .
 \label{ap:lu-telescope}
\end{equation}
Only transitions between low and high counts remain.

We now group the surviving contributions according to the links exposed at a transition. Mark the transition slot $i$. Record $i$ and every link except those internal to the strict prefix $1,\ldots,i-1$ or to the strict suffix $i+1,\ldots,N$. This record $\alpha$ includes loops at $i$ and fixes the adjacent counts, the ordered exposed indices and $J_i$. Grouping tables with this record gives
\begin{equation}
 Z_\alpha=\sum_{G\sim\alpha}
 (e_-^\dagger T_{>i}J_i T_{<i}e_+) D_G .
 \label{ap:lu-record}
\end{equation}
Here $G\sim\alpha$ means that $G$ realizes the record, and the steps are those of $G$. Equations~\eqref{ap:lu-wick} and~\eqref{ap:lu-telescope} give $\sum_\alpha Z_\alpha=\widetilde\Omega_0-\widetilde\Omega_1$.

Choose the high cut $s=s_\alpha$ among $i-1,i$. The initial and final counts are zero, so $1\leq s<N$. A single slot changes each count by at most one. Since $\sum_a\lambda_a=1$,
\begin{equation}
 b_0\leq w(\mathbf h(s))<b_0+1 .
\end{equation}
Thus at either adjacent cut at most $2H$ links cross, where $H\coloneqq\lceil(b_0+1)/\lambda_p\rceil$. Every recorded link crosses at least one of these cuts or is a loop at $i$. There are at most $4H+p$ such links. Each link has at most $pN^2$ choices. Including $i$, the number of records is $O(N^{1+2(4H+p)})$ for fixed $p,H$.

For each record, we can sum the internal matchings on the two intervals separately. Expand $J_i$ in the direct-sum bases. Its entries are bounded in number and magnitude since $H$ and the logical dimensions are fixed. Each entry fixes the hypothesis and the exposed logical indices on each interval. Since cancellation held on the whole space, the record imposes no conditions on the earlier or later counts. The two internal matchings thus vary independently.

An interval $I$ with boundary counts $\mathbf h$ exposes $h_a$ ket and $h_a$ bra indices at site $a$. Order the remaining $m_a=|I|-h_a$ slots on each side by time. The record fixes the remaining row and column endpoints in each interval. Their orders are independent of the internal matchings, and every pair of internal bijections is allowed. Fixing the exposed coordinates in the ket and bra products and padding the rest gives vectors $u,v$ of norm at most one. A matching $\pi$ gives the scalar $\tr(P_\pi\ket{u}\bra{v})$ on the logical indices and $P_\pi^\dagger/D_{\mathbf m}$ on the physical ones, with a factor $1/d_a$ per link. The sum is exactly $\mathcal W_{\mathbf m}(\ket{u}\bra{v})$ up to independent row and column orders. Its trace norm is at most $e^{\eta_N}=O(1)$ by Lemma~\ref{lem:lu-twirl}, also when $u\ne v$ or $I$ is empty. Transposing the whole strict prefix preserves this bound.

It remains to bound the contribution of the recorded links under partial transposition. The cut $s$ transposes the entire strict prefix and none of the strict suffix. Each recorded link on one side of the cut gives $I/d_a$ of trace norm one. A crossing link becomes the column $d_a^{-1}\sum_{x=1}^{d_a}\ket{x,x}$ or its adjoint, of trace norm $d_a^{-1/2}$, as in Fig.~\ref{fig:match}. Each physical index belongs to just one factor. Independent permutations of the row and column coordinates therefore put the contribution for each entry of $J_i$ into tensor product form. Multiplying the norms and summing the bounded number of entries gives
\begin{equation}
\begin{aligned}
 \|Z_\alpha^{\Gamma_s}\|_1
 &\leq C\prod_a (d_a^{-1/2})^{2h_a(s)}\\
 &\leq C'2^{-n w(\mathbf h(s))}\leq C'2^{-b_0n}.
\end{aligned}
\end{equation}
The second inequality uses $n_a=\lambda_a n+O(1)$ and $\sum_a h_a(s)\leq H$. This completes the decomposition.
\end{proof}

\subsection{Proof of Theorem~\ref{thm:lu-threshold}}
\label{app:lu-generic}

Here $p=8$ and $\lambda_a=1/8$ for every site. For a pure state $\ket{\zeta}$ write $\rho_S(\zeta)$ for its reduction to a set $S$ of sites. Given an eight-qubit reference $\ket{\varphi}$, let $\mathcal F_k(\varphi)$ be the set of eight-qubit pure states $\ket{\zeta}$, modulo global phase, satisfying
\begin{equation}
 \rho_S(\zeta)=\rho_S(\varphi), (|S|\leq k).
\end{equation}
These equalities use the same local bases for all $S$. Define
\begin{equation}
 \delta_\varphi\coloneqq
 \max_{\ket{\zeta}\in\mathcal F_2(\varphi)}
 d_{\rm LU}(\ket{\zeta},\ket{\varphi}).
 \label{ap:generic-radius}
\end{equation}
Equality of all two-site marginals already implies equality on each single site. Thus this definition agrees with Theorem~\ref{thm:lu-threshold}.

\begin{orbitlemma}[Which marginals the overlaps determine]
\label{lem:lu-marginals}
For Haar-almost every $\ket{\varphi}$ and each $h\in\{1,2\}$, a pure state $\ket{\chi}$ of arbitrary finite local dimensions agrees with $\ket{\varphi}$ on every overlap of cost at most $h/8$ if and only if it is LU equivalent, after zero padding, to a member of $\mathcal F_{2h}(\varphi)$.
\end{orbitlemma}

\begin{orbitlemma}[Distances compatible with the marginals]
\label{lem:lu-fibers}
For Haar-almost every $\ket{\varphi}$ the maximum in Eq.~\eqref{ap:generic-radius} is attained, $0<\delta_\varphi<1$, and $\mathcal F_4(\varphi)=\{\ket{\varphi}\}$ modulo global phase.
\end{orbitlemma}

\begin{figure}[ht]
\centering
\includegraphics[width=.96\columnwidth]{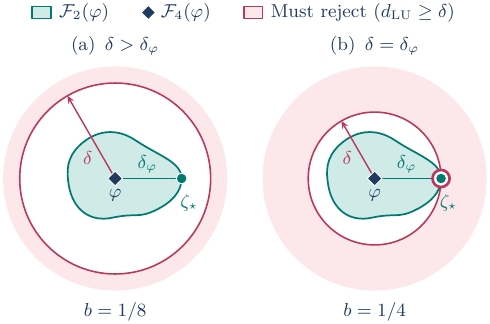}
\caption{\textbf{Why the memory threshold jumps.}
The teal region schematically shows the LU orbits that agree with a generic reference through cost $1/8$. Radial distance from the reference orbit (diamond) represents $d_{\rm LU}$. 
(a) For $\delta>\delta_\varphi$, none lies in the rejection region.
(b) At equality, the rejection boundary reaches the orbit of $\ket{\zeta_\star}$, a maximizer in Eq.~\eqref{ap:generic-radius}.}
\label{fig:lu-radius}
\end{figure}

\begin{proof}[Proof of Theorem~\ref{thm:lu-threshold}]
Fix a reference satisfying both lemmas. Every cost is a multiple of $1/8$ by Eq.~\eqref{ap:lu-cost}, and Lemma~\ref{lem:lu-finite} gives $b\geq\lambda_2=1/8$. By Lemmas~\ref{lem:lu-marginals} and~\ref{lem:lu-fibers}, agreement through cost $1/4$ fixes the LU orbit. Thus $b$ can only be $1/8$ or $1/4$.

By Lemma~\ref{lem:lu-marginals} with $h=1$, the greatest LU distance compatible with agreement through cost $1/8$ is precisely $\delta_\varphi$ (Fig.~\ref{fig:lu-radius}). If $\delta>\delta_\varphi$, every state that must be rejected is already separated at cost $1/8$. Otherwise, a maximizer $\ket{\zeta_\star}$ in Eq.~\eqref{ap:generic-radius} must be rejected, including at equality, so $b=1/4$. Equation~\eqref{eq:lu-width} gives the respective widths $9n/8+O(1)$ and $5n/4+O(1)$.
\end{proof}

\begin{proof}[Proof of Lemma~\ref{lem:lu-marginals}]
We first show that the marginals in common local bases determine every overlap of the specified cost. In an ordering of cost at most $h/8$, at most $h$ ket links from slot $j$ end earlier and at most $h$ end later, by the cuts immediately before and after $j$. All other sites at $j$ form self-loops. Tracing them out leaves a marginal on at most $2h$ sites. Contracting these marginals gives the overlap, since common local basis changes cancel on every link. This direction holds for every reference.

For the converse, suppose all overlaps through cost $h/8$ agree. We first show that each local support is two-dimensional. A cycle of length two or three at any single site costs at most $1/8$. For its reduced state $\rho_a$, the third elementary symmetric polynomial of the spectrum satisfies
\begin{equation}
 6 e_3=1-3\tr(\rho_a^2)+2\tr(\rho_a^3)=0,
\end{equation}
as for the reference. Nonnegative eigenvalues imply rank at most two, and the reference single-site purities are generically below one. Thus the supports are qubits. Restricting to them preserves overlaps and LU distance by the padding argument in Lemma~\ref{lem:lu-finite}.

We next use the overlaps to align the local bases simultaneously. For each $a$, choose a fixed partner $s=s(a)\ne a$. For either state, suppress its argument and write
\begin{equation}
 A_a\coloneqq\rho_a,
 B_a\coloneqq\tr_s[\rho_{as}(I_a\otimes\rho_s)] .
\end{equation}
Both are Hermitian and transform by conjugation at $a$ alone. Generically $[A_a,B_a]\ne0$ at every site. Vanishing is a polynomial condition in the real and imaginary parts of the amplitudes. For any chosen pair, the state $(\ket{000}+\ket{011}+\ket{111})/\sqrt3$ on $a,s$ and a third site, tensored with a product state elsewhere, has $\bra{0}[A_a,B_a]\ket{1}=1/27$. The finite union of exceptional sets has Haar measure zero.

Both matrices require only one open ket--bra pair. For $A_a$ trace out the other sites. For $B_a$, leave $s$ open on one copy, join both indices to $s$ on a second copy, and leave $a$ open there. Trace all unused sites. Closing the pair gives the trace. Joining two such constructions, scheduling the second in reverse order, gives the trace of their product. Thus cost $1/8$ determines
\begin{equation}
 \tr A_a, \tr B_a,
 \tr A_a^2, \tr B_a^2, \tr(A_aB_a).
\end{equation}
Since $\tr(\sigma_i\sigma_j)=2\delta_{ij}$ for the Pauli matrices $X,Y,Z$, these traces determine the scalar parts and the Gram matrix of the two Bloch vectors. The vectors are noncollinear for the reference and hence for both states. Their cross product fixes an orientation, so a proper rotation aligns the two pairs. A local unitary realizes this rotation. Since $A_a,B_a$ transform only at $a$, all sites can be aligned simultaneously.

The aligned bases allow us to reconstruct the marginals from joint expectations. At each site the four matrices
\begin{equation}
 I_a, A_a, B_a, i[A_a,B_a]
\end{equation}
span the Hermitian qubit operators. To obtain $A_aB_a$ or $B_aA_a$, attach $\rho_a$ to the corresponding end of the construction for $B_a$, keeping just one open pair.

To recover a product expectation on at most $2h$ sites, split the nonidentity sites into two groups of size at most $h$. Prepare the pairs of the first group one at a time. A single central copy closes those pairs and opens the second group. Complete the latter one at a time in reverse slot order. Reversing the schedule leaves the connections for $A_aB_a$ or $B_aA_a$ unchanged. At most $h$ pairs are open at any cut. Expanding the commutators thus gives each product expectation as a linear combination of overlaps of cost at most $h/8$. These expectations determine all the required marginals in the same local bases.
\end{proof}

\begin{proof}[Proof of Lemma~\ref{lem:lu-fibers}]
The set $\mathcal F_2(\varphi)$ is closed in compact projective space, so the continuous LU distance attains its maximum. The mean squared overlap of two eight-qubit pure states under independent local Haar unitaries is $2^{-8}$. The maximum is at least the mean, so $\delta_\varphi\leq\sqrt{1-2^{-8}}<1$.

For positivity, map $\mathbb{CP}^{255}$ to the $3\cdot8+9\binom82=276$ one- and two-site Pauli expectations. Its fibers are exactly the sets $\mathcal F_2$. This real analytic map has maximal rank $r_*$ almost everywhere, since the rank drop is a proper analytic condition on a connected manifold. At a maximal-rank point the rank is locally constant, so the fiber has local dimension $510-r_*\geq234$ by the constant-rank theorem. The LU orbit has dimension at most $\dim\mathrm{SU}(2)^8=24$ in projective space. The fiber thus contains a point outside the compact orbit, at positive LU distance.

Finally group the eight qubits into four pairs. This identifies the Haar distribution with that on four parties of dimension four. The four-qubit marginals include every two-party marginal for this grouping. These determine almost every pure reference among pure states up to global phase~\cite{wyderka2017marginals,zhang2024marginals}. This proves the claim about $\mathcal F_4(\varphi)$.
\end{proof}

\subsection{The LU orbit of the negative-sign state}
\label{app:lu-compute}

Let $\ket{\varphi_\pm}$ denote the states of Eq.~\eqref{ap:sign-state} in the local bases of edge vectors. Changing the phases in Eq.~\eqref{ap:edge-state} only changes these bases.

\begin{orbitprop}[The sign construction]\label{prop:lu-sign}
For $p=t\geq3$, $\lambda_a=1/t$ and $0<\delta\leq d_{\rm LU}(\ket{\varphi_+},\ket{\varphi_-})$,
\begin{equation}
 b(\ket{\varphi_-},\delta)=\gamma_t
 \coloneqq\lfloor t^2/4\rfloor/t .
\end{equation}
\end{orbitprop}

\begin{proof}[Proof of Proposition~\ref{prop:lu-sign}]
We first show that the two signs cannot be distinguished below cost $\gamma_t$, regardless of the number of copies. The signs are LU inequivalent by Eq.~\eqref{ap:sign-gap}. Any overlap distinguishing them contains a nonzero term that changes sign. By Eq.~\eqref{ap:edge-balance} each vertex occurs an odd number of times across its two lists. In any row and column orders, the parity argument of Lemma~\ref{lem:memory-decomp} therefore gives a prefix with $2\lfloor t/2\rfloor$ odd vertices. By Eq.~\eqref{ap:cross-count}, at least $2\lfloor t^2/4\rfloor$ edge labels occur an odd number of times in that prefix. Each forces a match across the cut, since internal matches use two occurrences. Half the links cross in each direction, so the cost is at least $\gamma_t$. The positive sign thus witnesses $b\geq\gamma_t$ throughout the stated interval.

For the upper bound, it suffices to identify the orbit of the negative-sign state. Suppose $\chi$ agrees with $\varphi_-$ through cost $\gamma_t$. This includes every overlap on $m\leq t$ copies. Indeed, giving each label weight $1/t$ makes each row and column sum one, so Eq.~\eqref{ap:open} bounds the cost by $\lfloor m^2/4\rfloor/m\leq\gamma_t$. We show that these overlaps fix the LU orbit. In particular, applying the same $k$-cycle on sites $S$ and identities elsewhere gives $\tr(\rho_S^k)$ for the reduction $\rho_S$ of $\chi$.

Suppose first that $t\geq4$. We use the two-site marginals to recover the support of the state in suitable local bases. A word is a string of local basis labels with nonzero amplitude. In the reference, each vertex gives one word and two words agree at most once. Tracing out all but two sites kills the off-diagonal terms. Each pair marginal is uniform on $2t$ label pairs and each single-site marginal is uniform on $t$ labels. The same nonzero spectra hold for $\ket{\chi}$, since for the corresponding rank $r=2t$ or $t$ the first three moments give $\tr[\rho_S(\rho_S-I/r)^2]=0$. Restrict each site to its support.

For distinct $a,b$ let $F_{ab}(H)\coloneqq\tr_b[\rho_{ab}(I_a\otimes H)]$. For $b,c\ne a$, possibly $b=c$, take Hilbert--Schmidt orthonormal Hermitian bases $\{H_i\},\{K_j\}$ at $b,c$. The sum
\begin{equation}
 \sum_{i,j}\|[F_{ab}(H_i),F_{ac}(K_j)]\|_2^2
\end{equation}
is a linear combination of four-copy overlaps. Indeed for Hermitian $A,B$ the squared Hilbert--Schmidt norm of the commutator is $2\tr(A^2B^2-ABAB)$. The trace closes the four indices at $a$, and $\sum_i H_i\otimes H_i=\mathrm{SWAP}$ closes the two occurrences at $b$, with the same identity at $c$. The sum vanishes on the reference, hence on $\ket{\chi}$. At each site all the conditional matrices therefore commute. Their simultaneous eigenbases make every pair marginal diagonal, since the Hermitian bases span the local matrix spaces over $\mathbb C$.

For distinct $a,b,c$, call a triple compatible if all three pairs occur. Its count is
\begin{equation}
 (2t)^3\tr_{abc}(\rho_{ab}\rho_{bc}\rho_{ca}),
\end{equation}
where missing sites carry identities. The trace is a three-copy overlap, swapping each site between its two occurrences. In $K_{t,t}$ any three pairwise incident edges share a vertex, since there are no triangles. The reference thus has $2t$ compatible triples. In $\chi$, every occupied pair at $a,b$ extends to at least one triple via a word. Since there are $2t$ pairs and $2t$ triples, the extension at every other site is unique. Each pair fixes a word, so the $2t$ words have equal probability and each single label occurs twice.

Join the two words sharing a label by an edge of its site color. No pair of words shares two labels, so the graph is simple and $t$-regular. A triangle would give a compatible triple not realized by a single word, contradicting uniqueness. The two neighborhoods of any adjacent vertices are then disjoint independent sets of size $t$. They exhaust the vertices, forcing $K_{t,t}$.

Having recovered the graph, we use the reference overlap to determine its edge colors and the remaining phase. Write the amplitudes as $u_v/\sqrt{2t}$ with $|u_v|=1$ and define $P\coloneqq\prod_{v\in L}u_v/\prod_{v\in R}u_v$ for the two sides $L,R$. Evaluate the $t$-copy overlap with the reference coloring, one label per cell, and multiply by $(2t)^t$. Equation~\eqref{ap:edge-balance} allows only $\kappa=0,\pm1$. If $\kappa=0$, both lists have the same multiset. Each ket word shares a label with every bra word, so at most one distinct word from each side occurs. If both occur, their unique shared color can appear only once per row and column. Each word could then occur only once per list, impossible for $t>2$. This leaves $2t$ constant assignments, each contributing one.

If $|\kappa|=1$, the lists enumerate opposite sides. Valid assignments are exactly the color-preserving isomorphisms from the reference graph, possibly exchanging sides. Each contributes $P$ or $P^{-1}$. On the reference the scaled overlap is $2t-A$, where $A\geq1$ counts its color-preserving automorphisms, since $P=-1$. Agreement forces an isomorphism, and composing it with the automorphisms gives all $A$ isomorphisms. Their unit-modulus terms sum to $-A$, so each is $-1$ and $P=-1$.

After relabeling, a local phase on an edge multiplies both endpoint amplitudes equally and preserves $P$. Root a spanning tree and match each leaf amplitude using its parent edge before removing the leaf. Equality of $P$ fixes the root amplitude.

It remains to handle $t=3$, where the two-site marginals can retain off-diagonal terms. For $t=3$ each coloring is cyclic up to row and column orders. Indeed, once the first row is fixed the other rows are its two cyclic shifts. Work modulo three with color $a=i+j$. Assign the edge in row $i$ and color $a$ local label $i+a$. The rows are the even permutations of $012$ and the columns the odd ones. The preceding tree argument with $P=-1$ identifies the reference with the totally antisymmetric three-qutrit state up to LUs.

The first three single-site moments give $I/3$ on each support. Put $H=\rho_{12}^{T_2}$, with $T_2$ transposing site $2$. Then $\tr H=1$ and $\tr H^2=\tr\rho_3^2=1/3$. For any eigenvalue $s$, Cauchy--Schwarz on the other eight yields $(1-s)^2\leq8(1/3-s^2)$, hence $s\geq-1/3$. For the reference, $\rho_{12}=(I-\mathrm{SWAP})/6$ and $H=I/6-\ket{\Omega_3}\bra{\Omega_3}/2$, where $\ket{\Omega_3}=3^{-1/2}\sum_{i=0}^2\ket{i,i}$. Opposite three-cycles at sites $1,2$ give $\tr H^3$, so $\chi$ also satisfies
\begin{equation}
 \tr[(H+I/3)(H-I/6)^2]=0 .
\end{equation}
Each eigenvalue contributes a nonnegative term. Thus only $-1/3$ and $1/6$ can occur, and $\tr H=1$ fixes their multiplicities to one and eight. Write $H=I/6-\ket{w}\bra{w}/2$. Since $\tr_2 H=I/3$, the vector $w$ is maximally entangled. Choose local unitaries $U,V$ with $(U\otimes V)\ket{w}=\ket{\Omega_3}$. Undoing $T_2$ conjugates the second unitary entrywise, so $U\otimes\overline{V}$ aligns $\rho_{12}$ with the reference marginal. The two pure states now purify the same marginal, so a unitary on site $3$ completes the alignment.
\end{proof}

Taking $b_0=\gamma_t$ for the two signs in Eq.~\eqref{ap:lu-gap} also gives the exponential estimation lower bound, since the gap in Eq.~\eqref{ap:sign-gap} is $4\varepsilon_t$.

\end{document}